\documentclass[11pt,letterpaper]{article}
\usepackage[margin=1in]{geometry}
\usepackage{amsmath,amssymb,amsthm,booktabs,tabularx,graphicx}
\usepackage{cite}
\usepackage[font=small,labelfont=bf,labelsep=period]{caption}
\usepackage{url,setspace,lineno}
\usepackage[hidelinks]{hyperref}

\newcommand{\figurecodecredit}[1]{}
\newcommand{\recoveryplotcredit}{}
\newcommand{\papertitle}{Persistent and Changing Higher-Order Dependence in Dynamic Vine Copulas}
\newcommand{\authorinstitution}{Kempner Institute for the Study of Natural and Artificial Intelligence at Harvard University}
\newcommand{\dvcmod}{\mbox{DVC-modulation}}
\hypersetup{pdftitle={\papertitle}}
\title{\papertitle}
\author{Houman Safaai\\[3pt]
\small \authorinstitution\\
\small \texttt{houman\_safaai@harvard.edu}}
\date{}
\begin{document}
\ifdefined\SupportEdition\else
\ifdefined\JournalEdition\doublespacing\linenumbers\fi
\maketitle
\ifdefined\JournalEdition\noindent\textbf{Short title:} Dynamic vine copulas for changing neural dependence\par\fi
\begin{abstract}
A change in association between two signals can reflect a change in their conditional relationship or in the mix of shared states. A dynamic vine copula builds a joint distribution from time-varying pair copulas. Our extension, DVC-modulation, fits separate temporal paths for a pair's baseline association and its modulation by conditioning variables within a switching vine. It compares absent, persistent and changing modulation while the surrounding dependence evolves. In simulations it recovered a conditional reversal that left every pairwise distribution unchanged. For a specified trio with 100 training observations per window, it localized abrupt episodes more accurately than segmented moment regression or a generalized additive pair copula. Among 50 variables, the search identified the participants, detected change and recovered every active and inactive window for 104 of 138 planted third-order episodes. Fourth-order recovery improved in a separate design without a persistent third-order term on the same pair. For binary cell participation in hippocampal ripples, we used a separate conditional-odds analysis with each rest's observed pair margins. In one of two testable first-cohort rats, the data supported a larger shift in three-way log odds across exploration for trios with overlapping place fields than for trios with separate fields. The pooled independent five-rat cohort showed the same contrast. A model of replayed locations and strengths reproduced most of the independent-cohort contrast and about half the contrast in the first-cohort rat. In the independent cohort, persistent three-cell predictors modestly improved whole-ripple prediction beyond replay, pair activity and synchrony. Although pooled association shifted between rests, allowing the coefficients for each place-field class to change gave no clear additional gain on held-out ripples.
\end{abstract}
\ifdefined\JournalEdition
\section*{Author summary}
When a rat rests after exploring a track, neurons that were active at nearby locations often fire together again. Three cells might participate together more often because the association between two of them strengthens when the third fires. They might also participate more often because the rat replays their shared location more frequently. We developed a vine copula model that distinguishes changes in a pair's association from changes in how other variables influence it. In simulations, it located a reversal invisible in every pairwise distribution and identified the participating variables in a larger population. For spikes, we compared groups of three cells with overlapping place fields against groups with separate fields. The change in three-cell association between rests was larger for overlapping fields in one of the two rats with sufficient data in the first cohort and in four of five rats in an independent cohort. A model of replay reproduced the difference between the groups in the independent cohort. A stable three-cell relationship also helped predict whole patterns of firing. These observations show how a change measured among three cells can arise when the activity represented by the wider population changes.
\fi
\section*{Introduction}
When two signals become more closely associated over time, the change may extend across the range of a third signal or occur only at particular values. The overall association can also rise if the system spends more time in a shared state where the two signals are already closely associated. Conversely, pooling observations can conceal a change when associations of opposite sign cancel. To distinguish these possibilities, we compare the pair at similar values of the third signal across time and ask how much of the observed change the wider population can explain.

This problem arises in recordings of social behavior, where several animals can be tracked throughout an encounter~\cite{Pereira2022}, and in neuroscience, where thousands of neurons can be recorded at once~\cite{Stringer2019}. Recording more variables can reveal shared influences, but it also increases the number of groups in which a pattern might appear by chance. Fifty signals already give 19,600 distinct trios before any time interval is chosen. We therefore separate the observations used to nominate groups and intervals from those used to evaluate their predictive value.

For continuous signals, a copula is the joint distribution of their percentiles. A vine expresses its density as a product of pair copula densities~\cite{Bedford2002,Aas2009}. Consider three signals $X$, $Y$ and $Z$. A vine rooted at $Z$ first fits the pairs $(X,Z)$ and $(Y,Z)$. Those fits give the percentile of each response among observations at the same $Z$. A third edge describes the association between these two conditional percentiles (Fig~\ref{fig:concept}B). A dynamic vine copula (DVC) allows edge parameters to vary over time~\cite{AlmeidaCzadoManner2016,KreuzerCzado2019}.

The companion DVC study follows each edge within one family (\mbox{DVC-smooth}) or along a path of families that includes independence (\mbox{DVC-switch})~\cite{SafaaiMarinVargas2026DVC}. Both keep the vine structure fixed and make the simplifying assumption within each window. The percentile assigned to a given response can vary with $Z$. The simplifying assumption holds the copula of the two conditional percentiles fixed across values of $Z$. A simplified vine can still contain higher-order terms in its log density, and a density with only pairwise log-density terms can have a conditional copula that varies with $Z$ (S1 Text, Section A).

\begin{figure}[!htbp]
\centering\ifdefined\JournalEdition\relax\else\includegraphics[width=\linewidth,height=.66\textheight,keepaspectratio]{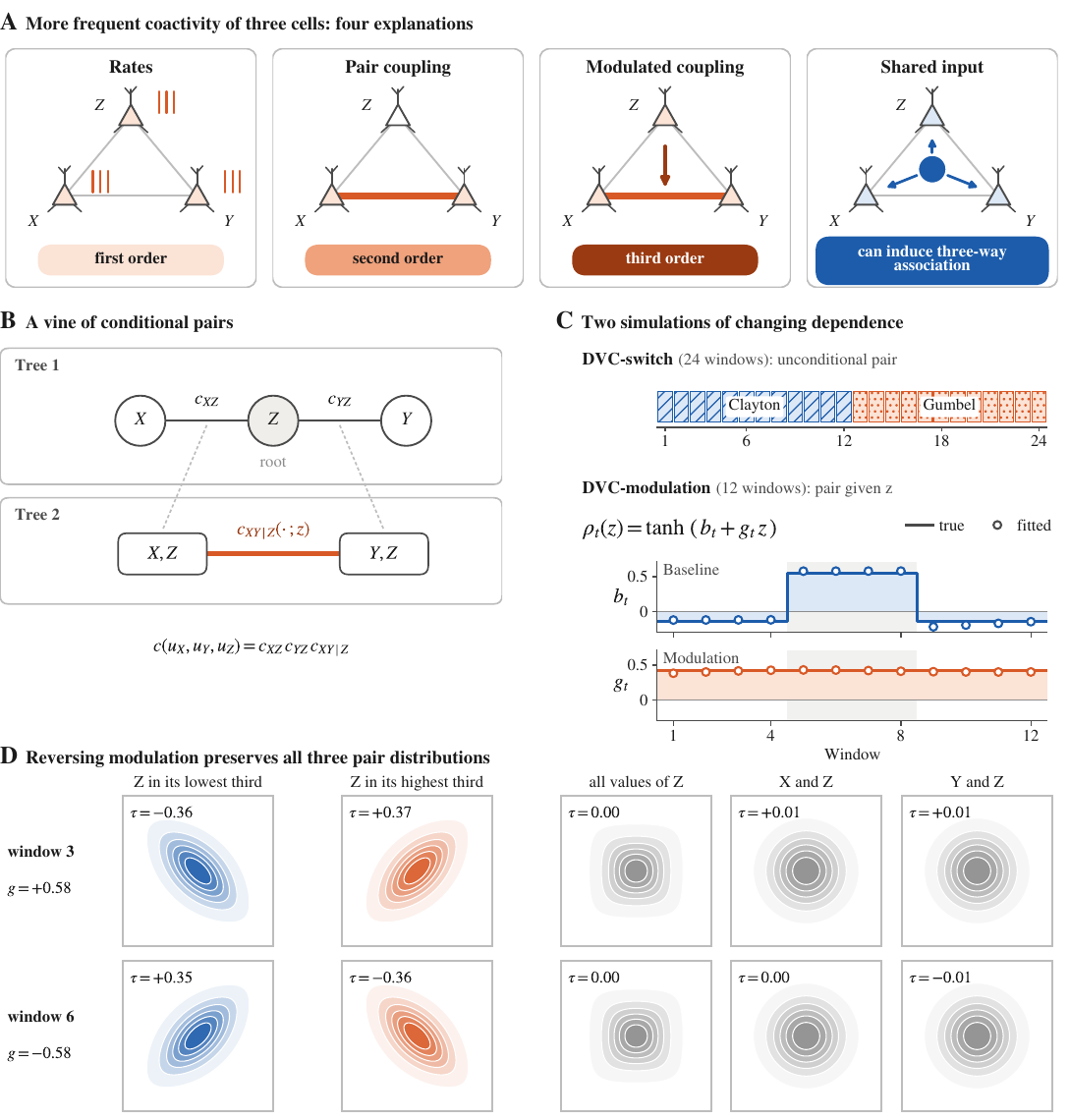}\fi
\caption{\textbf{How a third variable modulates a pair's association.} A, three cells can fire together more often when firing rates rise, pair associations strengthen, a third cell modulates a pair, or shared input becomes more frequent. B, two edges connect $X$ and $Y$ to $Z$. The third describes $(X,Y)$ given $Z$. Their densities multiply to give the joint density of the ranks. C, fits to two separate simulations. Above, \mbox{DVC-switch} follows a first-tree pair from Clayton to Gumbel across 24 windows~\cite{SafaaiMarinVargas2026DVC}. Below, a conditional Gaussian edge in a 12-window simulation has a changing baseline $b_t$ and persistent modulation $g_t$ (Fig~\ref{fig:worked}B). Lines show the true paths and circles the fits. D, conditional distributions in the lowest and highest thirds of $Z$ exchange places between windows 3 and 6 of the reversal in Fig~\ref{fig:worked}C. The pooled $(X,Y)$, $(X,Z)$ and $(Y,Z)$ distributions stay fixed. Contours are normal-score densities scaled to each panel's maximum. The displayed Kendall coefficients are estimates from 20,000 simulated draws. \figurecodecredit{the alternative explanations, the conditional vine and the family path in A to C}}
\label{fig:concept}
\end{figure}

Copula regression already allows covariates to influence a pair copula~\cite{AcarGenestNeslehova2012,VatterNagler2018}, and Copula-GP allows both parameters and mixture weights to vary with context in neuronal and behavioral recordings~\cite{Kudryashova2022}. Tests of the simplifying assumption ask whether a conditional copula varies across conditioning values~\cite{KurzSpanhel2022}. We ask whether the dependence on those values itself changes over time, and which variables and intervals support that conclusion.

We call this dependence on a conditioning variable \emph{modulation}. Starting from a \mbox{DVC-switch} background, \dvcmod{} fits separate temporal paths for a pair's baseline association and its modulation (Fig~\ref{fig:concept}C). A retained Gaussian modulated edge replaces that edge's background family in every window. Fitting all windows jointly lets us compare absent, persistent and changing modulation while the baseline and surrounding edges can evolve. When the participants are unknown, the search nominates subsets and intervals for validation. Here the order of a continuous modulation refers to the variables entering it in the chosen vine, with the specified features and predictor scale.

Hippocampal recordings give this distinction a biological interpretation. A place cell fires preferentially at particular locations. During brief episodes of hippocampal population activity called sharp-wave ripples, cells with nearby place fields often fire together again after exploration~\cite{WilsonMcNaughton1994,ONeill2008,LeeWilson2002}. An increase in three-cell coactivity could reflect changes in firing rates or pairwise associations, or a stronger association between two cells specifically when the third participates. Shared input can itself induce a three-cell association~\cite{Macke2011}. Here replay offers a competing explanation: the population may replay some track locations more frequently after exploration~\cite{Tirole2022}, bringing together cells with overlapping fields (Fig~\ref{fig:concept}A).

Neural population models have established how much joint spiking can be explained by firing rates and pairwise associations~\cite{Schneidman2006,Ganmor2011}. Simulations have varied triplet dependence while holding these quantities fixed~\cite{CaycoGajic2015}, and a state-space log-linear model identified a three-neuron interaction that strengthened during movement preparation in macaque motor cortex~\cite{Shimazaki2012}. In a larger recording the participants may also be unknown. Testing whether a particular group's relationship changes requires accounting for pairwise reorganization elsewhere in the population.

We use three analyses with different targets (Table~\ref{tab:targets}). In continuous simulations, we test whether \dvcmod{} can locate an episode on a specified edge and whether a population search can recover both the participants and their active windows. In hippocampal ripples, each neuron contributes a binary observation. A separate conditional-odds analysis compares three-cell association across rests, conditioning on each rest's observed pair margins. We then ask whether a change in replay content can reproduce that contrast and whether changing three-cell predictors improve prediction of whole ripples beyond replay, pair activity and synchrony.

\begin{table}[!htbp]\centering\small
\caption{\textbf{What each analysis measures.}}\label{tab:targets}
\begin{tabularx}{\linewidth}{@{}>{\raggedright\arraybackslash}p{0.21\linewidth}>{\raggedright\arraybackslash}X>{\raggedright\arraybackslash}X@{}}
\toprule
Analysis & Quantity estimated & Question \\
\midrule
Continuous dynamic vine & Change in a pair's conditional association per unit of a chosen feature, on the vine's predictor scale. & Can the fit locate an episode on a specified edge? Can the search recover both the participating variables and the active windows when neither is supplied? \\
Binary place-cell trios & Difference between class shifts in three-way log odds. Each trio keeps its observed pair margins in each rest. & Does three-cell association change more across rests for overlapping than for separate place fields? \\
Whole-ripple prediction & Joint log probability of the participation pattern, obtained by predicting cells in a fixed order. & After accounting for replay, pair activity and synchrony, does allowing class coefficients to change improve held-out prediction? \\
\bottomrule
\end{tabularx}
\end{table}

\section*{Results}
\subsection*{Separating the time course of a pair from modulation by a third variable}

\dvcmod{} replaces the simplified copula of a conditional edge with a pair copula whose association depends on the conditioning variables. Consider a pair of continuously measured variables $X,Y$ and a third variable whose value is expressed as a normal score $z$, the standard normal quantile of its percentile. The conditional rank of $X$ is its percentile given the third variable, and likewise for $Y$. A copula specifies how these two conditional ranks vary together after accounting for the marginal distributions. In a Gaussian copula its parameter is the correlation $\rho$ of the normal scores of these ranks. In window $t$ we write
\begin{equation}\label{eq:example}
 \rho_t(z)=\tanh(b_t+g_t z).
\end{equation}
At $z=0$ the correlation of the two conditional normal scores is $\rho_t(0)=\tanh(b_t)$. Thus $b_t$ is the baseline on the Fisher-transformed correlation scale, and $g_t$ is the change on that scale per unit increase in $z$. A constant $g_t$ defines persistent modulation on this scale even when $b_t$ varies (Fig~\ref{fig:concept}C). To display the association, we use conditional Kendall correlation, the probability of concordance minus the probability of discordance for two independent draws at the same $z$. Reversing $g_t$ exchanges the associations at low and high $z$ (Figs~\ref{fig:concept}D and~\ref{fig:worked}C).

The reversal preserves the pairwise distributions under the following conditions. Let $Z$ have a symmetric distribution and give $X$ and $Y$ standard normal conditional margins for every $z$. Reversing $g_t$ at fixed $b_t$ exchanges the conditional pair laws at $z$ and $-z$. Averaging over $Z$ therefore gives the same distribution of $(X,Y)$ before and after the reversal. The other two pairwise distributions also stay fixed because the conditional margins do. Pairwise distributions therefore contain no information about the reversal in this example (Fig~\ref{fig:worked}E).

In a multivariate vine the pair may have several conditioning variables. We give a single-variable feature or a product of two features its own coefficient path $g_{p,t}$, alongside the baseline, so that $\rho_t(z)=\tanh\{b_t+\sum_p g_{p,t}f_p(z)\}$ (Materials and methods). An edge in tree $\ell$ is conditioned on $\ell-1$ earlier roots. A modulation's order counts the two variables in the pair and the variables in its feature. A single-variable feature therefore gives a third-order term and a two-variable product a fourth-order term on the conditional predictor scale. The definition depends on the root order of the vine, the features and the scale. Unlike the order of a log-linear interaction, this order is relative to the vine: a law with only pairwise log-density terms can have a modulated conditional pair, and a law with higher-order terms can have none (Section A of S1 Text gives an example of each).

\begin{figure}[!htbp]
\centering\ifdefined\JournalEdition\relax\else\includegraphics[width=\linewidth,height=0.78\textheight,keepaspectratio]{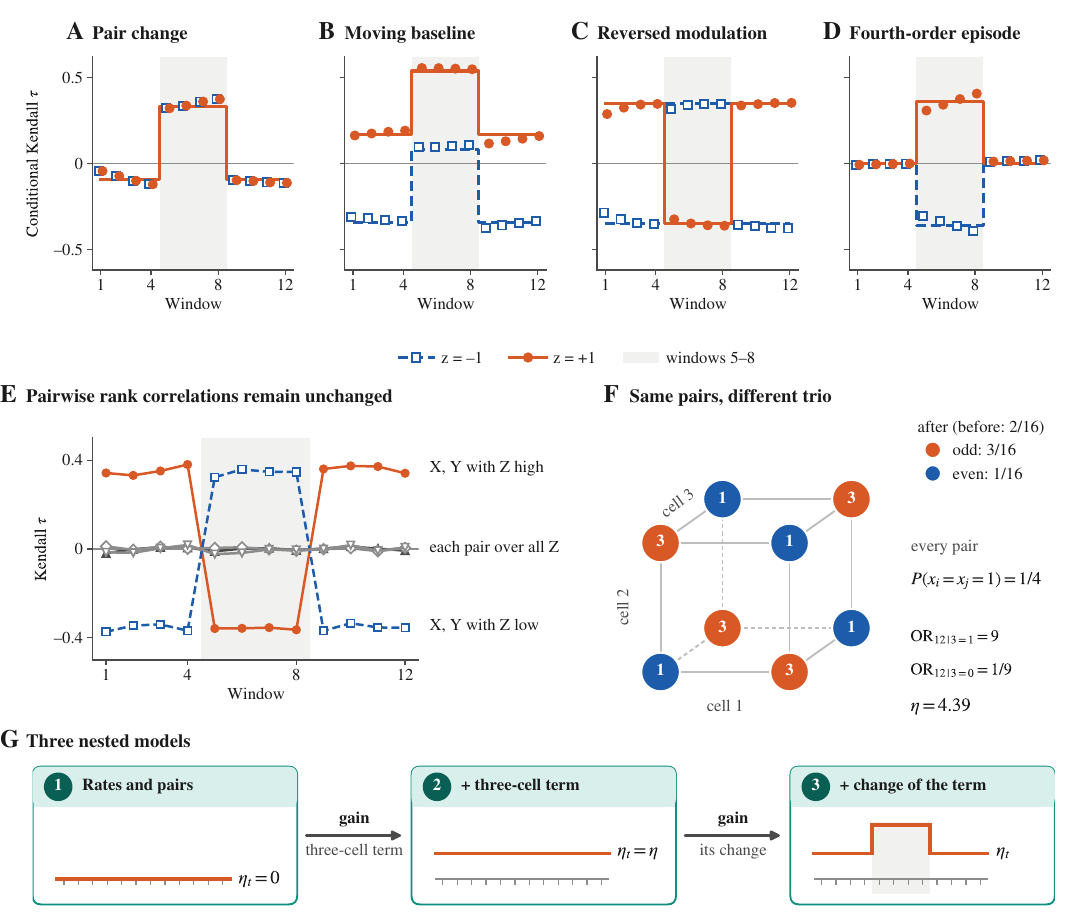}\fi
\caption{\textbf{A three-way change can leave all pairwise distributions unchanged.} A--D, conditional Kendall's $\tau$ at $z=-1$ (dashed lines, open squares) and $+1$ (solid lines, filled circles). Lines show the true values, symbols the fits. Each window has 300 training and 300 tuning observations. Shading marks windows 5--8. A and B change the baseline with absent or persistent modulation. C reverses the modulation. D changes the effect of a product of two conditioning variables, with $z$ denoting their product. E, rank correlations from 4,000 draws per window in C. The reversal is visible within the lowest and highest thirds of $Z$. Each pair has zero population $\tau$. F, the eight binary patterns before and after a shift that preserves every pair margin. Discs give the probabilities after the shift in sixteenths (3 for odd parity, 1 for even). G, the three paths show absent, persistent and changing three-cell association. Rates and pair associations may vary in all three. The arrows compare predictions on the same held-out observations. Simulated conditional correlations are clipped to $[-0.98,0.98]$. \figurecodecredit{the binary example and model comparisons in F and G}}
\label{fig:worked}
\end{figure}

For a binary trio the corresponding quantity has a particularly simple interpretation. Let $\mathrm{OR}(X,Y\mid Z=z)$ denote the odds ratio between two spike indicators when the third equals $z$. It is the odds that $X=1$ when $Y=1$ divided by the corresponding odds when $Y=0$. The three-way log odds is
\begin{equation}\label{eq:trio}
 \eta=\log\mathrm{OR}(X,Y\mid Z=1)-\log\mathrm{OR}(X,Y\mid Z=0).
\end{equation}
It has the same value whichever cell is called $Z$. For a strictly positive three-cell table, specifying all three pairwise margins leaves just one free coordinate, which $\eta$ determines uniquely (Materials and methods). In Fig~\ref{fig:worked}F, all eight binary patterns initially have probability $2/16$. Transferring $1/16$ from each even-parity pattern to each odd-parity pattern leaves every pair's joint firing probability at $1/4$. The pair odds ratio becomes 9 when the third cell fires and $1/9$ when it is silent, giving three-way log odds of 4.39. A persistent nonzero $\eta$ supports a three-cell association. Evidence that $\eta$ changes requires an additional comparison over time (Fig~\ref{fig:worked}G). A shift of $\eta$ by $\delta$ multiplies the ratio of the pair's odds ratios with and without the third cell by $e^{\delta}$; it does not measure how often all three cells fire together.

\subsection*{Localizing abrupt episodes on a specified edge}
We first asked how accurately an estimator could locate an episode known to exist. We supplied the pair and its modulator, withheld the change times and gave all five estimators the same conditional ranks. Each dataset contained 24 windows and either one episode or three recurring episodes. The single-episode designs differed in whether the baseline and surrounding pairs changed. We compared \dvcmod{} with segmented moment regression, a generalized additive pair copula, a smooth modulation fit and a windowwise switching modulation fit (Fig~\ref{fig:ends}A--C and S1 Text, Section B). On independent observations we marked a window active if the absolute fitted slope reached half its peak for that path. Exact localization required every window to be classified correctly, including gaps. This criterion scores the timing of a known episode.\label{sec:joint}

At 100 training observations per window, \dvcmod{} recovered every active and inactive window in 150 of 240 datasets. Segmented moment regression did so in 121 and the additive copula in 94 (Fig~\ref{fig:ends}C). At 250 observations \dvcmod{} retained a smaller advantage over both comparators. At 1,000 all five methods recovered every episode. This advantage was specific to localizing abrupt episodes on a specified edge. When the modulation varied gradually, the smooth fits estimated its trajectory about as accurately as \dvcmod{} (S1 Text, Section B). In a separate simulation, the association near the center of the third variable had the opposite sign to that in its tails, and the reversal exchanged them. Once both methods could use bounded functions of its percentile, likelihood and moment fitting identified the reversal equally often on the Gaussian pair. Their relative accuracy for predicting joint events varied across laws (S1 Text, Section B).

\subsection*{Recovering participants and active windows in a population}
We then withheld both the participants and the times. We fixed the maximum candidate order before generating 64 datasets from eight 50-variable laws. The search considered triples in seven laws and both triples and quartets in the eighth. It learned the vine order from training data and nominated subsets and intervals. Separate observations supported tuning, confirmation and final scoring within each window (Fig~\ref{fig:ends}D). Table~\ref{tab:paths} illustrates two outcomes in a single dataset. One retained term was consistent with persistent modulation. For another, the search identified both episode boundaries and the change test rejected a constant coefficient. The table also shows a family path from the companion study.

In a secondary analysis, exact recovery required three conditions. The selected subset had to be correct, the change test had to reject persistence, and all active and inactive windows had to match the generating path. The search met this endpoint for 104 of 138 abrupt third-order episodes and 4 of 24 fourth-order episodes (Fig~\ref{fig:ends}E). In the fourth-order design each target pair also had a persistent third-order term. When we removed those terms and generated fresh datasets, the same estimator recovered 20 of 24 episodes. In this design, overlapping terms accounted for much of the difficulty. Recovery also depended on vine order for U-shaped modulation and on sample size for Clayton pairs (S1 Text, Section B).

\begin{figure}[!htbp]
\centering\captionsetup{skip=4pt}\ifdefined\JournalEdition\relax\else\includegraphics[width=\linewidth,height=.645\textheight,keepaspectratio]{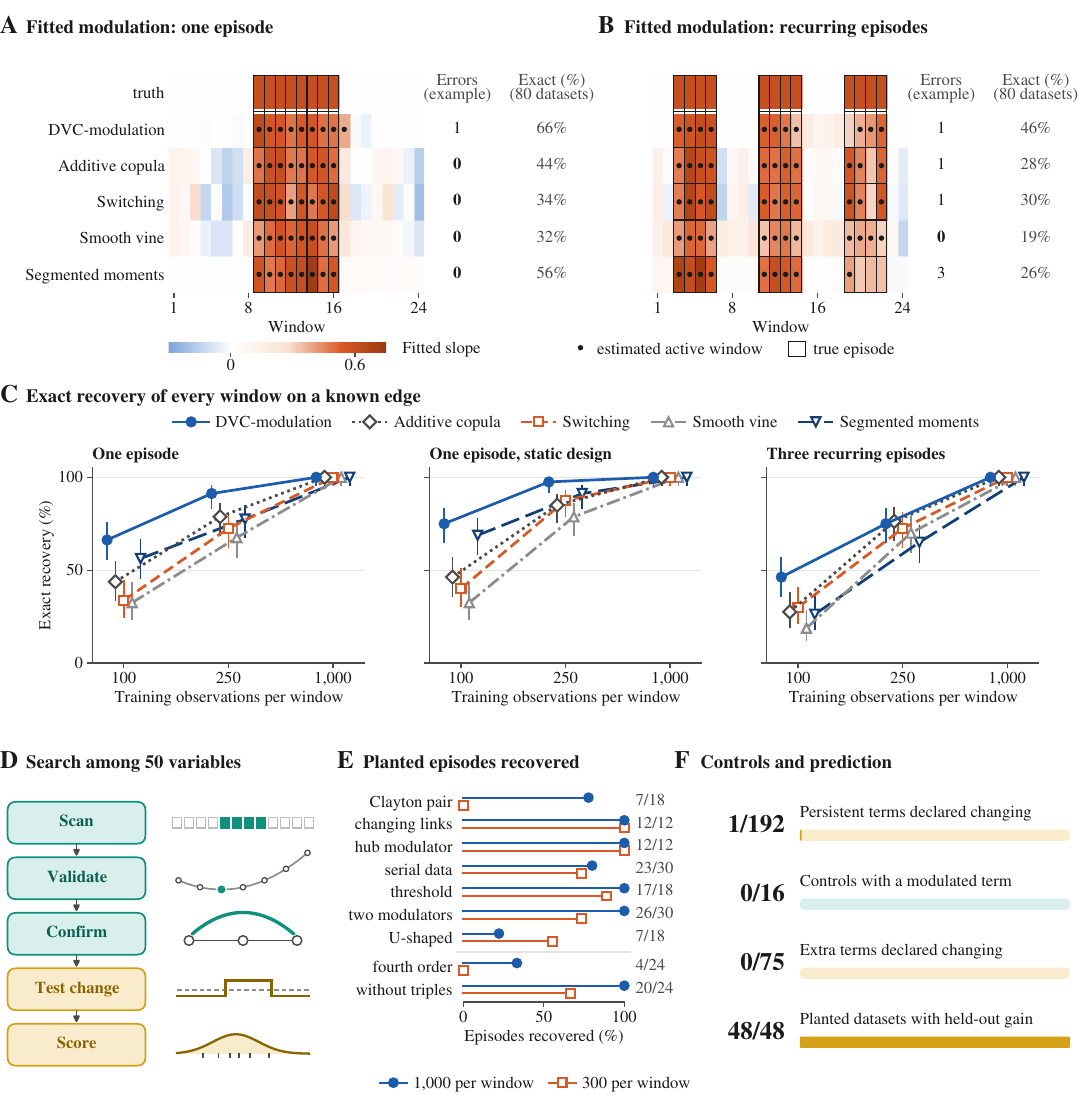}\fi
\caption{\textbf{Recovering modulated subsets and their active windows in simulations.} A, B, true and fitted modulation in the first single- and recurring-episode datasets (seed 980000, strength 0.6, 100 training observations per window). Outlines mark true episodes. Dots mark windows reaching half the peak absolute fitted slope on independent observations. The adjacent columns give misclassified windows (bold means none) and the share of 80 datasets with every window correct. C, exact recovery by design and training size (two strengths, 40 seeds each, 95\% Wilson intervals). The switching comparator fits modulation window by window, and the smooth comparator fits across windows. D, the 50-variable search screens, validates and confirms terms. The change test reuses confirmation data. Predictive scores use independent observations. E, exact recovery requires the correct participants, change declaration and active windows. Circles mark 1,000 training observations per window and squares 300. Counts pool both sizes. In the changing-link law a modulator's link to its hub strengthens. In the threshold law its effect is a step. Fourth-order episodes share a pair with a persistent triple except in the last row. Section B of S1 Text (Table S3) describes the eight laws, the isolated quartets and the six gradual terms scored separately. F, false change declarations, retained terms in controls and gains over the simplified vine. Bar colors correspond to the steps in D. \figurecodecredit{the population search in D} \recoveryplotcredit}
\label{fig:ends}
\end{figure}

None of the 16 controls without planted modulation retained a modulated term. The fit kept additional terms in some planted datasets, but declared none of them changing. It declared one persistent planted term changing (Fig~\ref{fig:ends}F). All 48 planted datasets gained held-out log density over the simplified vine.\label{sec:protocol}

A separate blind search asked where weak, signed linear reversals were lost. Among 40 fresh weak reversals, weighted moments nominated the correct trio and boundary in 33 datasets and likelihood fitting did so in 22. With the same held-out density requirement, each approach confirmed four. Finding a candidate was therefore easier than showing that its change improved prediction. This blind comparison covered signed linear modulation. Reversals invisible to the ordinary third moment were assessed with the trio supplied (S1 Text, Section B).

\begin{table}[!htbp]
\centering
\caption{\textbf{From the switching background to a test for changing modulation.} The three stages correspond to fitting the background, selecting modulated edges and testing for change (steps 1--2, 3--6 and 7) in the population search (Materials and methods). The first row shows a family path fitted by \mbox{DVC-switch} in the companion study in a separate five-variable simulation with 24 windows. The next two rows identify the participating variables and fitted intervals for one 50-variable simulation with 12 windows. Section B of S1 Text describes both simulations.}
\label{tab:paths}
\small
\fbox{\strut\enspace DVC-switch background\enspace}\enspace$\longrightarrow$\enspace
\fbox{\strut\enspace Fit and confirm modulation\enspace}\enspace$\longrightarrow$\enspace
\fbox{\strut\enspace Test for change\enspace}\par\medskip
\begin{tabularx}{\linewidth}{@{}>{\raggedright\arraybackslash}p{0.27\linewidth}>{\raggedright\arraybackslash}p{0.30\linewidth}>{\raggedright\arraybackslash}X@{}}
\toprule
Fitted edge or modulation & Path across windows & What the fit found \\
\midrule
DVC-switch on pair $(0,1)$ & Clayton (1--12), then Gumbel (13--24) & The association shifts from joint lower-tail to joint upper-tail extremes. \\
\addlinespace
Variable 6 modulating pair $(33,46)$ & Active throughout (1--12) & The trio is retained. Its modulation is consistent with persistence. \\
\addlinespace
Variable 35 modulating pair $(2,49)$ & Inactive (1--4), active (5--8), inactive (9--12) & The search identifies the trio and both episode boundaries. The term passes the test of change. \\
\bottomrule
\end{tabularx}
\end{table}

\subsection*{Place-cell trios across a novel experience}
A continuous trajectory and a binary spike pattern call for different measurements. For each sharp-wave ripple we recorded which cells fired within 100~ms around its peak. The experiment supplied the boundary between rests. We asked whether three-cell association, measured by the difference in conditional log odds ratios in Eq~\ref{eq:trio}, changed more after exploration in trios with similar place fields than in trios with separate fields.

A cell's \emph{place field} describes how its firing rate varies with location during running. We classified trios using those fields before examining joint activity at rest. All three pairs in an overlapping trio had similar fields. In a separate trio, the fields of every pair were uncorrelated or negatively correlated (Fig~\ref{fig:hippocampus}B). The two classes sample the same ripples and broad changes of state within a recording. A shift in which places are replayed could still affect them differently.

Individual trios seldom provided enough events to estimate their own change (Fig~\ref{fig:hippocampus}D). Each trio therefore retained its own baseline three-way association, while trios in the same class shared a before-to-after shift $\delta$. We conditioned on each rest's observed pairwise margins separately, allowing those margins to differ between rests. Our primary contrast was $\Delta_{\mathrm{class}}=\delta_{\mathrm{overlap}}-\delta_{\mathrm{separate}}$. A positive contrast can arise if both classes increase, or even if both decrease and the overlapping class decreases less. Fig~\ref{fig:hippocampus}E shows how the pair associations themselves changed.

\begin{figure}[!htbp]
\centering\captionsetup{font=footnotesize,skip=4pt}\ifdefined\JournalEdition\relax\else\includegraphics[width=\linewidth,height=.835\textheight,keepaspectratio]{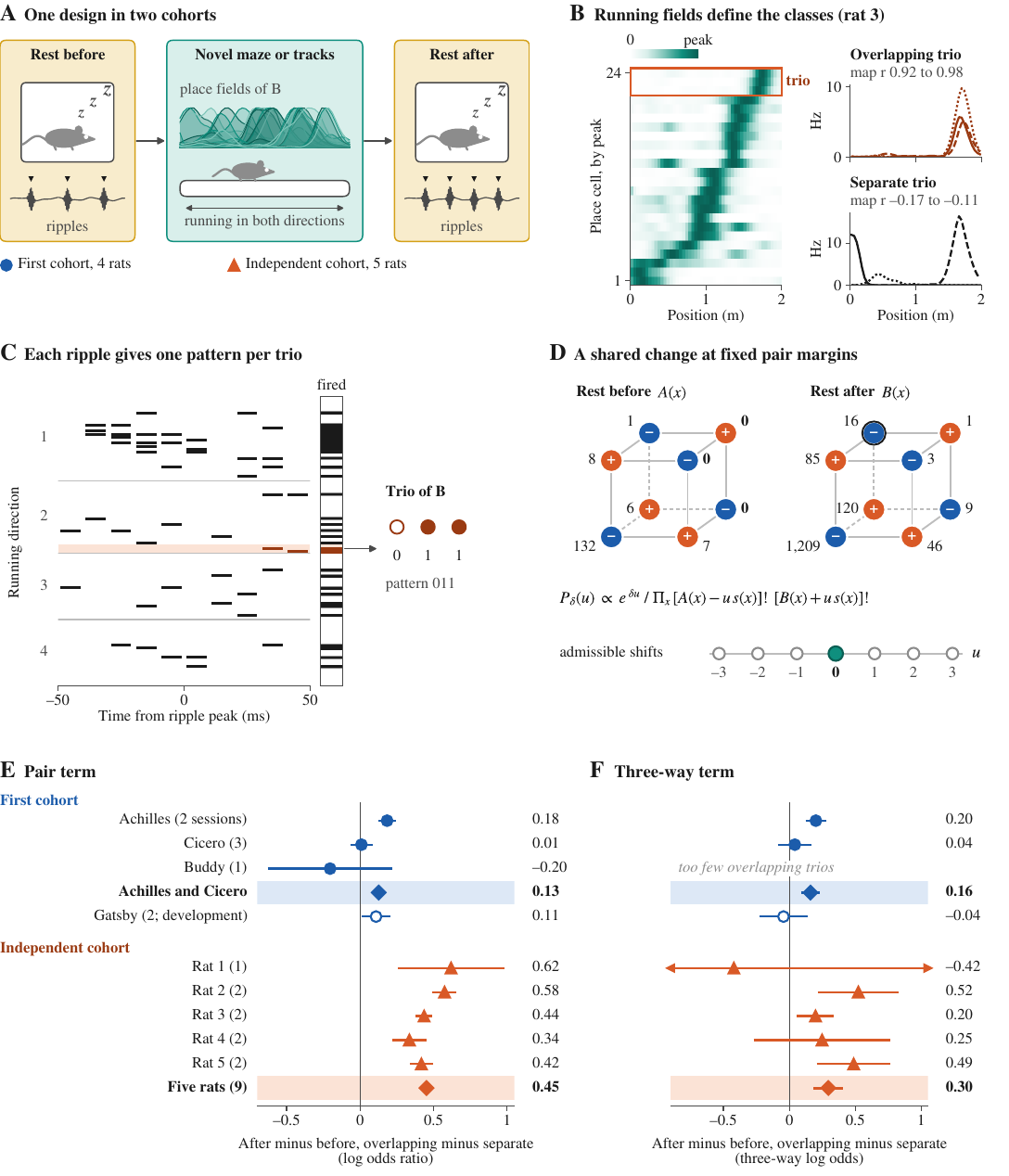}\fi
\caption{\textbf{Place-field overlap and the change in three-cell association.} A, rest before and after a novel maze (four rats) or two tracks (five rats). B, fields in rat 3's second session, peak-scaled at left and in Hz at right, with pairwise map correlations. C, one ripple. Shading marks the overlapping trio and the last column shows participation within 100~ms. D, its eight pattern counts in the two rests. The ring marks pattern 011 from C. Only the observed allocation (filled circle) preserves these margins, so this trio alone gives no information about the shift. E, F, overlapping minus separate class shifts in pair and three-way log odds, with 95\% intervals. Diamonds pool animals, open circles mark Gatsby, whose recordings were used to set the analysis rules, and arrows indicate intervals continuing beyond the axis. Parentheses give session counts. Buddy supplied too few overlapping trios for F. S1 Text, Section C gives the selection rules. \figurecodecredit{the recording design and trio-count diagram}}
\label{fig:hippocampus}
\end{figure}

In the first cohort, rats slept before and after exploring a novel maze~\cite{GrosmarkBuzsaki2016}. We developed the analysis in Gatsby and reserved the other three rats for evaluation. Two had enough overlapping trios to estimate the contrast. It was positive in both Achilles sessions (pooled estimate 0.20 log units, 95\% interval 0.12 to 0.28). Cicero's estimate was smaller and less precise (0.04, $-0.09$ to 0.17). The pooled contrast met the prespecified criterion (0.16, 0.09 to 0.23). The stricter criterion requiring evidence in each testable rat was not met (S1 Text, Section C).

In the independent cohort, five rats explored two novel tracks~\cite{Tirole2022}. Three-way log odds increased by 0.362 in overlapping trios and by 0.066 in separate trios. The pooled class contrast was 0.30 log units (95\% interval 0.18 to 0.41), with positive estimates in four of five rats (Fig~\ref{fig:hippocampus}F).

The pooled intervals describe uncertainty within these recordings. Clustering by sleep bout or five-minute block changed them little. Rat 3 supplied about 65\% of the information for the independent cohort's overlapping-trio shift. Omitting each rat in turn gave pooled contrasts from 0.25 to 0.46. The estimated mean across rats was positive, but the prediction interval for a new rat extended below zero (S1 Text, Section C).

Matched simulations addressed a different source of uncertainty. In the first cohort, bias and the estimated standard error each exceeded a prespecified bound in one simulation setting. In the independent cohort, the direct three-cell coupling was fixed in a changing-pair control, yet the marginal trio contrast shifted because it averages over other cells within activity strata. We therefore checked the intervals against an independently estimated marginal target. With the standard-error adjustment specified before analyzing the recordings, 10 of 200 intervals missed that target under the simulated laws (S1 Text, Section C).

To assess how much of the contrast could arise from pairwise reorganization, we simulated session-specific populations with changing pair couplings and shared activity. Models that reproduced both population participation and the observed pair changes produced a mean three-way contrast of 0.01 log units across the seven qualifying sessions, compared with 0.33 in the recordings (Fig~\ref{fig:checks}A). The class contrast also remained positive after matching ripples on local delta power, a correlate of sleep state. In Achilles it was similar in ripples scored as sleep and as drowsy or waking (Fig~\ref{fig:checks}B). The independent cohort had no expert sleep scoring. Matching accounts for measured state correlates. Unmeasured differences between rests remain possible.

\begin{figure}[!htbp]
\centering\ifdefined\JournalEdition\relax\else\includegraphics[width=\linewidth,height=0.78\textheight,keepaspectratio]{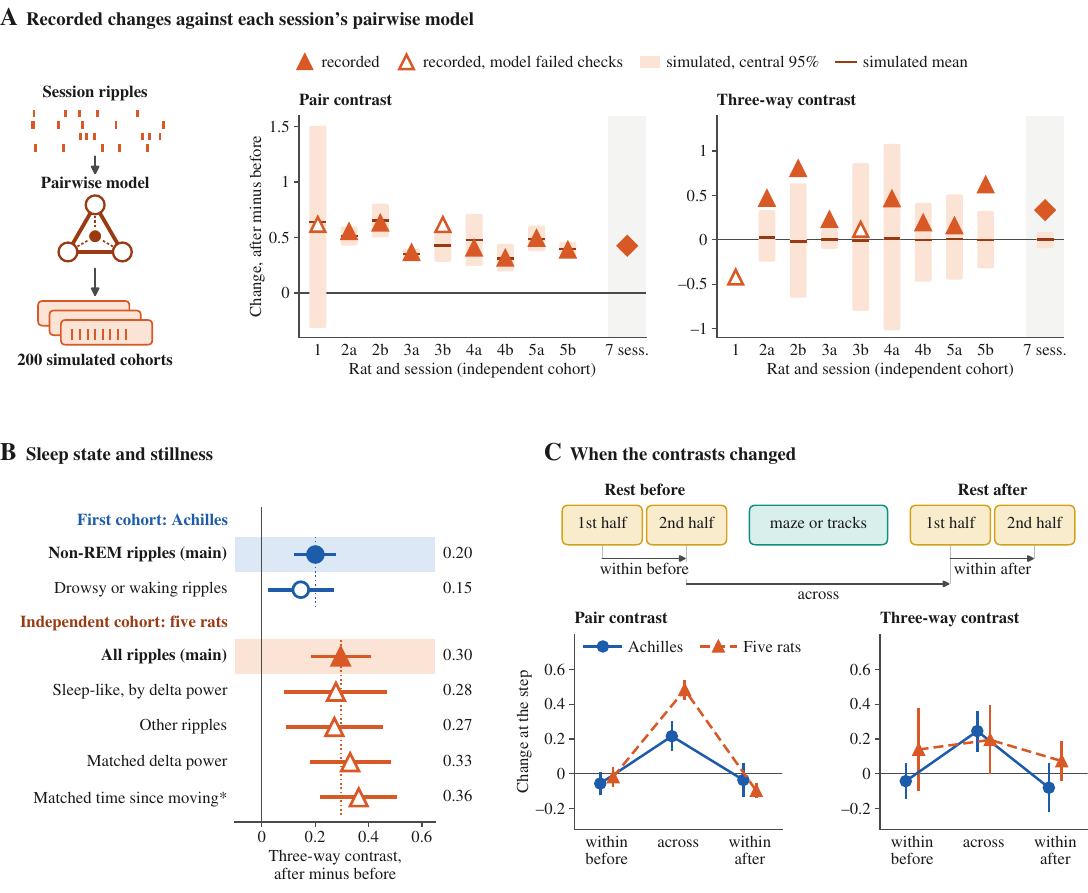}\fi
\caption{\textbf{Pairwise controls, sleep state and timing of the three-cell change.} All contrasts compare overlapping with separate trios, in log odds ratio units for pairs and three-way log odds for trios. A, recorded session contrasts (triangles) and the means and central 95\% ranges from 200 cohorts simulated with session-specific pair couplings and shared activity. Open triangles mark two sessions whose simulations missed the pairwise tolerances. The diamond pools the other seven. Rat 1 had only two usable simulated trio estimates, so its range is omitted. Session labels follow the original study. B, filled symbols and dotted lines give the main estimates. Open symbols show restrictions by sleep score in Achilles and by delta power, matching on delta power, or matching on time since movement in the independent cohort. The asterisk identifies the retrospective movement comparison. C, estimated contrasts from the first to the second half of each rest and across exploration (second half before to first half after). Bars give 95\% intervals. \figurecodecredit{the pairwise control and timing diagrams in A and C}}
\label{fig:checks}
\end{figure}

The independent cohort reproduced the difference between rests, but its onset was less precisely localized. In Achilles the largest observed change spanned the maze. In the independent cohort the contrast had changed by 0.14 log units (standard error 0.12) between the halves of the first rest. It rose by 0.19 (0.10) across the tracks and by another 0.07 (0.06) during the second rest (Fig~\ref{fig:checks}C).

\subsection*{A replay-content model reproduces much of the trio contrast}\label{sec:replay}
Could changes in the places represented during rest account for the class contrast? A ripple representing a stretch of track can recruit cells with overlapping fields even if those cells participate independently given the stretch and the strength of its activation. We examined Achilles, where the initial contrast was resolved, and the independent five-rat cohort. Section D of S1 Text gives the additional first-cohort results.

\begin{figure}[!htbp]
\centering\captionsetup{font=footnotesize}\ifdefined\JournalEdition\relax\else\includegraphics[width=\linewidth,height=.78\textheight,keepaspectratio]{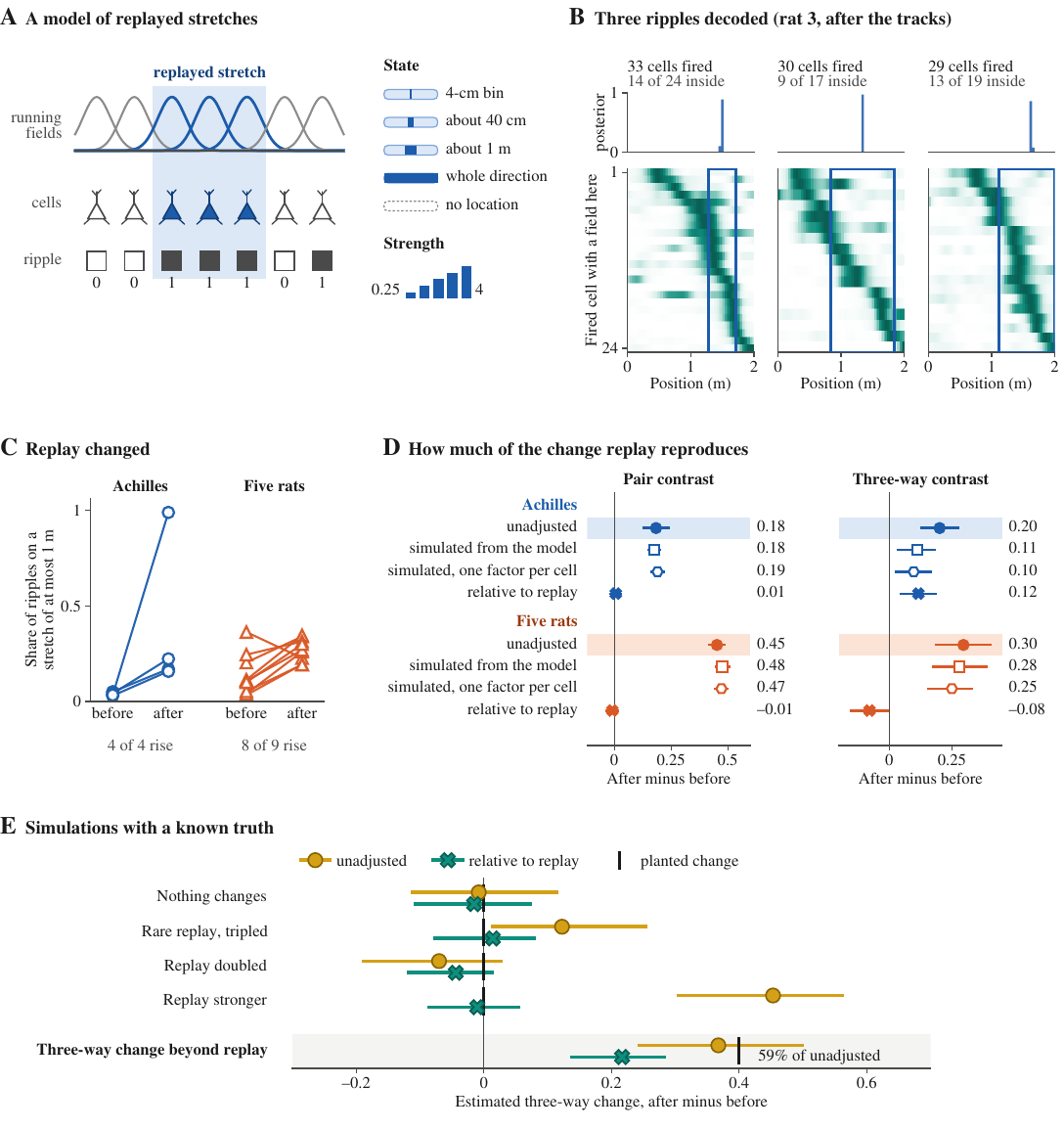}\fi
\caption{\textbf{How much of the three-cell change can replay explain?} A, cells participate independently given a ripple's spatial state and strength. The no-location state averages each cell's running map. B, three post-track ripples from rat 3's second session. Above are posterior probabilities by stretch center. Below are active cells' fields scaled to their peaks. Outlines mark the most probable stretch and counts give the field peaks inside it. C, fitted share on stretches up to about 1~m before and after exploration, by hemisphere or session. D, overlapping minus separate class shifts in the recordings, unadjusted (circles) or relative to replay inferred from other cells (crosses), with 95\% intervals. Squares and hexagons show means and central 95\% ranges of 200 simulated cohorts with rest-specific or shared cell rate factors, respectively. The replay-relative contrast is estimated separately. The three contrasts have no additive interpretation. E, unadjusted and replay-relative contrasts in 32 simulated cohorts per scenario (mean and central 95\%). Vertical ticks mark the planted change, zero or 0.4 log units. The percentage is relative to the mean of the unadjusted estimates. S1 Text, Section D gives the selection rule and identifies the post-exploration estimate of 0.99. \figurecodecredit{the replay model in A}}
\label{fig:replay}
\end{figure}

We fitted a model of spatial content and strength to each rest using place fields measured during running (Fig~\ref{fig:replay}A). Each ripple represents either a track stretch, ranging from one 4-cm bin to an entire running direction, or a spatially averaged state. In the averaged state, called \emph{no location} in the model, each cell's rate is its mean across the included spatial bins. Cells participate independently given the state and strength. The model estimates which locations an event represents without reconstructing their temporal order within that event. After exploration, the averaged state had a fitted weight above one half in 12 of 13 recordings. Its weight measures how often the spatially averaged description fits, leaving open whether those ripples contained biological replay.

In ripples assigned to a track stretch, active cells tended to have fields on that stretch (Fig~\ref{fig:replay}B). After exploration the fitted share on stretches up to about 1~m rose in all four Achilles hemispheres and eight of nine independent-cohort sessions (Fig~\ref{fig:replay}C). Data simulated from the model reproduced most of the independent cohort's class contrast and about half of Achilles's (Fig~\ref{fig:replay}D). Holding each cell's rate factor fixed across rests gave similar predictions, although separate factors fitted the recordings better (S1 Text, Section D).
We also estimated a replay-relative contrast directly from the recordings. For each trio we inferred replay from the other cells in that ripple and estimated the trio's departure from the resulting prediction. The observed, simulated and replay-relative contrasts thus come from separate fits and have no additive interpretation. The replay-relative estimate was $-0.08$ log units in the independent cohort, within the range for data simulated from the replay model. In Achilles it was $+0.12$, above all 200 simulated values. The model also fitted Achilles's ripples less well. In matched simulations a change in replay alone moved the unadjusted estimate while leaving the replay-relative contrast near zero. An additional planted three-cell change remained visible after adjustment (Fig~\ref{fig:replay}E). The Achilles result identifies a discrepancy with this particular model of replay.

\subsection*{Do changing three-cell terms improve prediction of whole ripples?}
The trio analysis averages over other cells within activity strata. A shift in that marginal contrast leaves open whether changing class coefficients are needed to predict the population once replay and other cells' activity are known. We compared persistent and changing predictors on the same held-out ripples (Fig~\ref{fig:whole}A). We ordered cells by their place fields and predicted each cell's participation given replay and the preceding cells in that order. The order defines a factorization of one ripple's participation pattern. Spike times within the ripple play no role in that order. The product of these predictions gives the probability of the whole ripple.

Beyond replay, predictors for individual active cells gave the largest gain, and population synchrony (the number of active preceding pairs) added a smaller one. We then counted the pairs that would complete an overlapping or a separate trio with the cell being predicted. Each count had one coefficient shared across its class. In the independent cohort, persistent class coefficients added 1.92 nats per 1,000 held-out ripples, or 33.5 nats across 17,436 ripples (block-based standard error 10.5, Fig~\ref{fig:whole}B). Most of the gain came from the separate-field coefficient. In all nine sessions a cell was less likely to fire when it would complete a separate-field trio, given replay, pair activity and synchrony. The overlapping-field coefficient was close to zero. In Achilles the gain was small relative to its uncertainty. Allowing the coefficients to change together or separately between rests gave no clear additional predictive gain in either cohort.

\begin{figure}[!htbp]
\centering\captionsetup{skip=4pt}\ifdefined\JournalEdition\relax\else\includegraphics[width=\linewidth,height=.755\textheight,keepaspectratio]{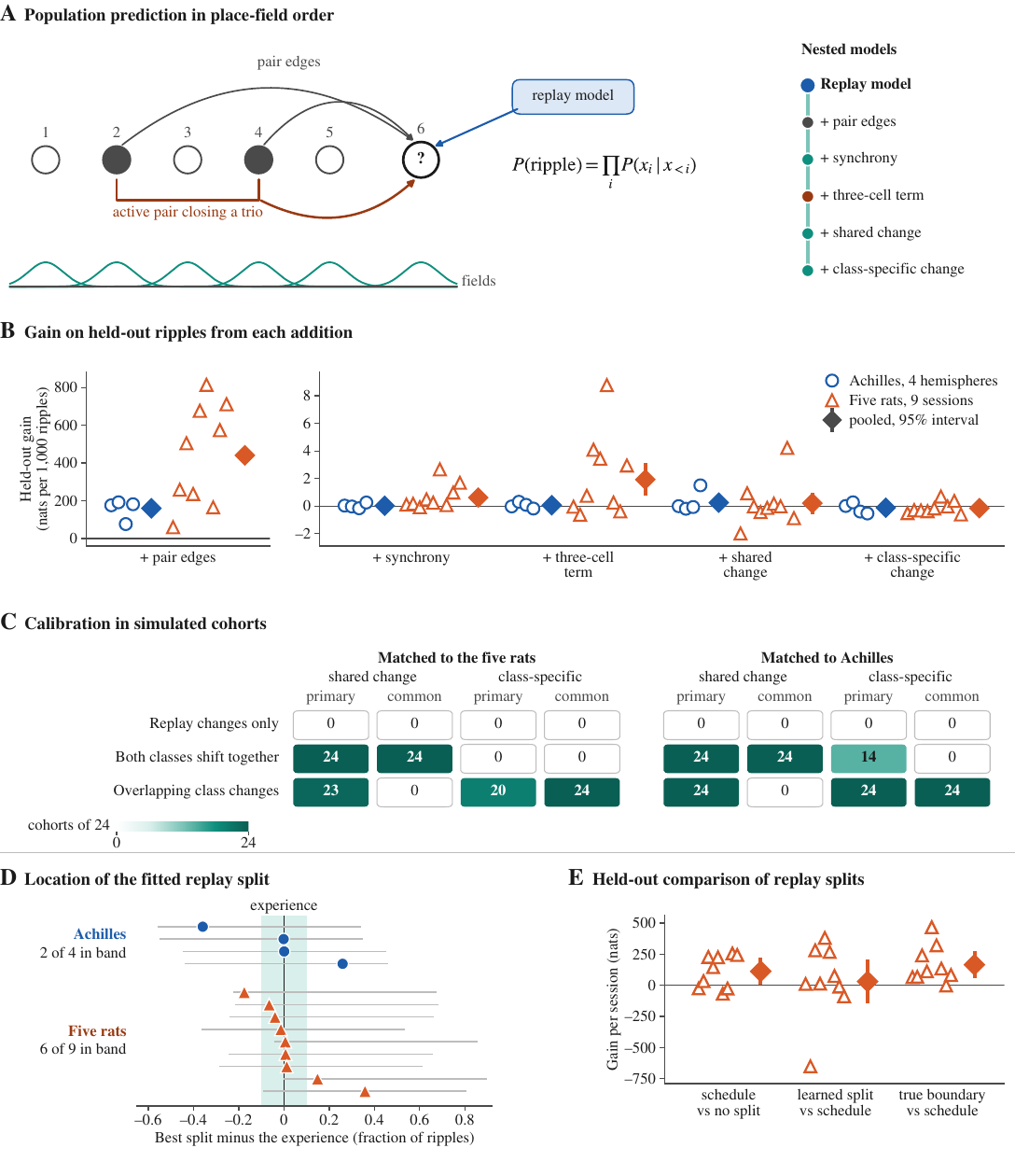}\fi
\caption{\textbf{Whole-ripple prediction and the timing of replay.} \emph{Prediction and calibration (A--C).} A, cells are predicted in place-field order within the same ripple. Each model adds one predictor and is scored on the same held-out blocks. B, gains by recording (points) and across recordings (diamonds), with block-based 95\% intervals. Pair edges have their own vertical scale. C, cohorts out of 24 per simulated condition in which a shared change improved on persistence, or a class-specific change improved on a shared change, by 1.96 blocked standard errors. Class counts are per training-fold standard deviation (primary scale) or per additional active pair (common scale). Rows give the simulated truth. Only the last includes a class-specific change. Shading follows the count. \emph{Timing (D,E).} D, the best-fitting split of the replay model in each recording, relative to exploration (lines, range of candidate splits). Shading marks one tenth of the ripple sequence on either side. E, held-out comparisons in the independent cohort: the schedule (a split at one third of the ripple sequence) against no split, and the learned split and the true boundary against the schedule. Triangles show sessions and diamonds their mean with 95\% intervals. \figurecodecredit{the population predictor in A}}
\label{fig:whole}
\end{figure}

Whether the two class coefficients change equally depends on the units of their predictors. In simulations matched to the independent cohort, the comparison detected a planted class-specific change in most cohorts and detected none under replay alone. In Achilles-matched simulations, a change shared on the original recording scale could appear class-specific after the two counts were standardized separately in each training fold. We therefore repeated the comparison per additional active pair in either class. This common unit distinguished shared from class-specific changes in the tested simulations. On the recordings it again gave no clear predictive gain for a class-specific change (Fig~\ref{fig:whole}C and S1 Text, Section D).

\subsection*{Can ripple activity locate the change in replay?}

We selected the split from activity along the ordered sequence of ripples. The criterion used no exploration labels, although cross-validation blocks were formed within the known rests. Distance from exploration was measured in numbers of ripples. A persistent residual modulation predicted held-out ripples better than a model that estimated a change point in those coefficients. For replay, the best-fitting split fell within one tenth of the sequence length on either side of the exploration boundary in six of nine independent-cohort sessions and two of four Achilles hemispheres (Fig~\ref{fig:whole}D). A retrospective schedule based on the planned rest durations always split at one third of the sequence. It fell within the same distance in six of nine sessions. In the independent cohort the schedule predicted held-out observations better than an unsplit replay model, and the known boundary improved on the schedule. The split learned from ripple activity scored similarly to the schedule. Its gain over an unsplit model fell below the prespecified threshold (Fig~\ref{fig:whole}E and S1 Text, Section D). The recordings support a difference between rests more clearly than they pinpoint its onset.
\section*{Discussion}
In the hippocampal recordings, the change in three-cell association across a novel experience was larger for trios with overlapping place fields than for trios with separate fields, and a change in replay could reproduce much of that difference. Hippocampal place-cell pairs reactivate after exploration~\cite{ONeill2008}, and firing rates during replay carry information about which track was explored~\cite{Tirole2022}. We used place fields measured during running to group trios independently of their ripple activity. Fixing each rest's observed pairwise margins allowed us to estimate the additional three-cell association, which still averages over the locations and strengths represented across ripples. In the independent cohort, changing the mixture of replayed locations and strengths reproduced most of the observed contrast, even with one rate factor per cell across both rests. Predicting whole ripples revealed a persistent relationship as well. Given replay, pair activity and overall synchrony, a cell had a lower predicted probability of firing when it completed a trio representing three separate locations. Allowing this relationship to change between rests gave no clear additional predictive gain. An increase in three-cell association across experience can therefore coexist with a stable conditional predictor of population activity.

The opposite difficulty arises when pooling hides a real change. In the reversal in Fig~\ref{fig:worked}, the association between two variables reverses at particular values of a third while all three pairwise distributions stay fixed. \dvcmod{} gives baseline association and modulation separate time courses. This makes it possible to test a changing modulation against a persistent one while allowing the surrounding pairs to evolve in both models. Copula regression can also represent the reversal~\cite{VatterNagler2018}. In the abrupt-episode benchmark, the estimators differed in how they pooled observations across time. With 100 and 250 training observations per window, \dvcmod{} recovered every active and inactive window more often than either the additive copula or segmented moment regression. The companion study asks the complementary question of how the dependence of each vine edge changes type over time~\cite{SafaaiMarinVargas2026DVC}.

At an independent Gaussian edge, the likelihood score for modulation is a cross-product of the two conditional normal scores, weighted by the proposed modulating feature. This gives a practical division of labor for signed linear reversals. The moment can nominate a trio and a time. Fitting the proposed vine edge then supplies a conditional distribution and lets us compare its predictions with absent and persistent modulation on independent observations. With the trio supplied, bounded features of the conditioning percentile also helped the likelihood fit recover a reversal it had often missed. Across the laws studied, the vine's ability to model change gave no consistent advantage in forecasting joint events (S1 Text, Section B).

In a group of moving animals, one could ask whether the turning rates of two animals become more closely associated as a third speeds up, and whether an alarm changes that relationship. Answering it requires observations across comparable speeds before and after the alarm. If speed and event time coincide, the data cannot separate their contributions. Even without an event marker, one can search training windows for candidate participants and episodes, then ask whether those episodes improve prediction on held-out repetitions. For binary spikes in prespecified periods, the conditional odds estimator compares three-cell association while allowing each period its own observed pair margins. A population model scored on new events can then test whether differences in what the animal represents account for the measured shift. Independent animals, and a comparison condition when experience is the proposed cause, address questions that additional ripples from the same animal cannot settle.

\subsection*{Limitations of the study}

We tested the continuous trajectory estimator and the search for participants and active windows only in simulations. The hippocampal recordings test a class contrast of fixed-margin three-way log odds for binary spikes and a separate predictor of whole ripples. The first cohort gave a clear contrast in Achilles and an imprecise estimate in Cicero. The independent cohort met its prespecified pooled criterion, although one animal contributed most of the information and the prediction interval includes a negative contrast in a new rat. Achilles also retained a trio-level discrepancy after adjustment for replay, in recordings where replay itself was less accurately modeled. Neither that discrepancy nor the negative predictive coefficient for separate-field trios identifies a cellular mechanism. The rests on either side of exploration differed in time as well as experience. The independent cohort supports a difference between rests more clearly than it resolves the time or cause of the change.

The number of recorded variables and the order of an interaction pose different challenges. Within a specified maximum order, the search can identify participating subsets and estimate their active windows. Among 50 variables we tested features involving one or two modulators of a pair, corresponding to triples and quartets. The number of candidate subsets grows combinatorially as more modulators enter a single feature. Recovery at fifth and higher orders remains untested. Time-varying mixed graphical models also search for higher-order terms by fitting regularized regressions for each variable on the others~\cite{HaslbeckWaldorp2020}. A direct comparison on the same planted subsets and intervals remains open.

For continuous variables the order of a modulation is a property of the fitted conditional predictor. Changing the root order of the vine can change which edge carries the effect. Features absent from the search can be missed, and even a correctly represented feature can be difficult to separate from a persistent term on the same pair. For three binary variables the three-way log odds is invariant to the choice of conditioning cell, although a shared state can induce it. Table~\ref{tab:targets} distinguishes these targets from the whole-population prediction score. Because selection and change testing share the confirmation sample, applications require empirical calibration under the intended sampling design.

\paragraph{What the comparisons establish.} Identifying a dependence, locating a change in it and improving prediction are distinct results. In the simulations, separating baseline association from modulation let us recover changes that disappeared on pooling over the modulator. In the recordings, a shift in marginal three-cell association was compatible with a change in replay content and persistent class coefficients. The trio contrast describes what changed across ripples. The population comparison asks whether allowing three-cell coefficients to change improves prediction after accounting for replay and other cells' activity.
\section*{Materials and methods}
\subsection*{DVC-modulation: model, objective and algorithm}
\paragraph{Background based on DVC-switch.}
The analyst supplies repeated observations in successive windows and specifies the candidate feature types and maximum order. The window width sets the temporal resolution. Training data set the percentile scale of each variable. The companion benchmark used a separate scale within every window. In the population search here, training-data tests choose whether to pool windows directly, pool after aligning their location and scale, or keep a separate scale in each window. We select one root order using average absolute Kendall correlations. This construction gives a canonical vine (C-vine). At each level a root pairs with every later variable, conditional on the roots already visited. The product of these conditional pair copulas yields the joint copula density~\cite{Aas2009}. We retain the fixed-vine construction and dynamic programming over edge-family paths from \mbox{DVC-switch}~\cite{SafaaiMarinVargas2026DVC}. The amortized vine estimator of Safaai~\cite{Safaai2026VDC} fits simplified edges with a pretrained network. Here we use parametric families. At each tree level we fit the candidate states in every window by maximum likelihood. The population search allows independence, Gaussian, Student $t$ and Frank copulas, and Clayton and Gumbel copulas in four orientations including the unrotated family. The companion benchmark used only unrotated Clayton and Gumbel copulas. Write $k_s$ for the number of parameters of state $s$, $n_t$ for the number of training observations in window $t$ and $\bar\ell_t(s)$ for the mean training log likelihood of the fitted state. Dynamic programming then selects for each edge the path of states $s_1,\ldots,s_T$ that minimizes
\begin{equation}\label{eq:switch}
 \sum_{t=1}^{T}\Bigl[\frac{k_{s_t}}{n_t}-\bar\ell_t(s_t)\Bigr]+\sigma\sum_{t=2}^{T}\mathbf{1}_{s_t\neq s_{t-1}},
\end{equation}
the Akaike criterion of each window divided by $2n_t$ plus a cost $\sigma$ for each change of state. The parameters are refitted in every window, so they can vary while the family persists. In the 50-variable population search we fixed the base switching cost at $\sigma=0.05$ before fitting. In the known-edge timing benchmark, all estimators used the same lower-tree background with $\sigma=0.08$ (S1 Text, Section B). In the population search, serial dependence multiplies the base cost for each edge by $(1+q)/(1-q)$, where $q$ is the product of the two variables' lag-one autocorrelations, capped at 0.98, and every window in which the edge is not independent costs $[(1+q)/(1-q)-1]/\bar n$, with $\bar n$ the mean number of training observations per window (S1 Text, Section A). The drift and activity costs of \mbox{DVC-switch} are otherwise zero. The background gives each candidate modulation a time-varying reference against which to compare it. The family path in Table~\ref{tab:paths} illustrates the original estimators, for which validation data selected these costs (S1 Text, Section B).

\paragraph{The modulated edge.}
For a candidate edge $e$ we transform its two conditional ranks to normal scores and model them with a Gaussian pair copula. For an edge that joins root $r$ to a later variable $j$ given the earlier roots $D$, the conditional ranks are $F_{j\mid D}(u_j\mid u_D)$ and $F_{r\mid D}(u_r\mid u_D)$, computed by the fitted lower trees. In window $t$ and at conditioning values $z$ the correlation is
\begin{equation}\label{eq:edge}
 \rho_e(t,z)=\tanh\Bigl[b_e(t)+\sum_{p=1}^{K}g_{ep}(t)\,f_{ep}(z)\Bigr].
\end{equation}
Here $b_e(t)$ is the baseline path and $g_{ep}(t)$ is the modulation path of feature $f_{ep}$; Eq~\ref{eq:example} omits the edge index. A feature is linear or quadratic in one earlier variable, or the product of two earlier variables. Its argument is a normal score: either the innovation of an earlier root, which is the normal score of its conditional rank given the roots before it, or that variable's marginal normal score. Validation data choose between the two for each edge. Eq~\ref{eq:example} is the case of one linear feature. The implementation limits the magnitude of the correlation to 0.98. A retained modulated edge is always this Gaussian copula. It replaces the edge's \mbox{DVC-switch} family path in every window, so a tail-specific family and a modulation are not combined on one edge. First-tree edges have no conditioning variable and cannot be modulated. After a modulated edge is selected, retained edges in higher trees are fitted on the updated conditional ranks; all other edges keep their background states and parameters and are only evaluated on those ranks.

\paragraph{Objective.}
Write $\ell_e$ for the Gaussian copula log likelihood of the edge over all training observations, and index its $K+1$ paths by $p$, with $\theta_0=b_e$ and $\theta_p=g_{ep}$ for $p\ge1$. Each path consists of segments of consecutive windows. The baseline covers every window, and a modulation is zero outside its segments. Let $\mathcal{S}_p$ be the set of segments of path $p$, $J_p$ their number, $\theta_{p,S}$ the values of path $p$ in the windows of segment $S$, $\Delta^{2}$ the second difference across consecutive windows, $\theta_p(t+1)-2\theta_p(t)+\theta_p(t-1)$, and $n_t$ the number of training observations in window $t$. We use the penalized objective
\begin{equation}\label{eq:objective}
 -\ell_e+\sum_{p=0}^{K}\lambda_p\sum_{S\in\mathcal{S}_p}\bigl\|\Delta^{2}\theta_{p,S}\bigr\|_2^2
 +\sum_{p=0}^{K}\kappa_p\bigl(J_p-\mathbf{1}_{p=0}\bigr)+\gamma\sum_t n_t\sum_{p=1}^{K}\theta_p(t)^2 .
\end{equation}
The second term penalizes curvature within a segment. A linear trend has zero curvature penalty. The segment penalty charges $\kappa_p$ for each additional baseline segment and each active modulation segment. This cost is what lets a modulation switch on and off at estimated windows. The last term is a small ridge penalty, with $\gamma=10^{-3}$. The objective allows each path its own smoothness $\lambda_p$ and segment cost $\kappa_p$. Validation data choose one setting of $(\lambda_p,\kappa_p)$ for the baseline and one shared by all modulation paths of an edge, so the two kinds of path can change on different time scales. We alternate two updates. With the other paths fixed, dynamic programming finds the segmentation of one path under a local quadratic approximation~\cite{StorathKieferWeinmann2019}. Fisher scoring then refits the coefficients. Section A of S1 Text gives the optional inclusion cost, the identifiability conditions and the selection grid.

\paragraph{Absent, persistent and changing modulation.}
We compare three models for a candidate edge. Its baseline can change in all three. The modulation is absent ($g\equiv0$), persistent (one constant coefficient on the predictor scale) or changing (a segmented path). The search first asks whether there is evidence for modulation at all. A retained term must be active in at least one fitted window, and its edge must improve on both a baseline-only fit and the background copula in held-out comparisons (Algorithm, steps 5 and 6).

For each retained term, we test whether its coefficient can remain constant while the baseline and the other terms change. A one-step estimate in each window starts from the fit under that null hypothesis. The statistic measures the precision-weighted improvement over a constant when a piecewise-linear path is fitted, with a cost of 6 for each additional piece. We draw 399 random half-samples within windows, refit the ranks and lower trees, and center the window estimates to obtain a reference for sampling variation under constancy. For a positive observed improvement, the $p$-value is one plus the number of reference statistics at least as large, divided by 400.

We require support for change in the fitted orientation, in each alternative orientation supported by validation, and in joint fits for terms that share a pair. We take the largest of the applicable $p$-values and apply the Benjamini--Hochberg procedure at nominal level 0.05 across retained terms~\cite{BenjaminiHochberg1995}. We classify a retained term as changing when it meets this criterion. Otherwise we report the retained term as \emph{consistent with persistence}. Held-out data support its presence. A constant coefficient on the predictor scale remains compatible with the observations even when the fitted path is active in only some windows. The change test reuses the observations that confirmed retention. S1 Text explains the limits of the multiplicity adjustment (Section A) and reports the empirical calibration (Section B).

\paragraph{Algorithm.}
The population search uses disjoint observations for fitting, validation, confirmation and final scoring. With serial dependence we use consecutive stretches with gaps and estimate variability from blocks. The first two steps construct the adapted switching background described above.
\begin{enumerate}
\item \emph{Scales and order.} Learn each variable's percentile scale on training data and choose the C-vine root order.
\item \emph{Background.} Fit the \mbox{DVC-switch} family path of every edge by Eq~\ref{eq:switch} and compute its conditional ranks.
\item \emph{Scan.} On each edge from the second tree on, compute in every window the studentized mean of the product of the two conditional normal scores and a centered candidate feature of the earlier variables. Scan runs of contiguous windows for the largest standardized sum of these statistics, and keep at most the three strongest features whose maximum exceeds the 0.999 quantile of its null distribution.
\item \emph{Fit.} Estimate the baseline and modulation paths of each candidate edge by minimizing Eq~\ref{eq:objective}. Validation data choose the feature coordinates, the smoothness and the segment costs.
\item \emph{Select.} Keep a modulated edge only if some term is switched on and the edge improves on its baseline-only fit by at least two standard errors on validation data. A gain is the mean per-observation difference in held-out log density, and its standard error is the standard deviation of those differences, or of their block means, divided by the square root of their number.
\item \emph{Assemble.} Build the vine from lower to higher trees, refitting each kept edge on the conditional ranks of the vine assembled so far. Install the edge only if it improves on its background family by two standard errors on validation data and again on confirmation data. If the assembled vine does not raise the mean confirmation log density above that of the background, return the background.
\item \emph{Test.} For each retained modulation, test a changing path against a constant coefficient on the confirmation data.
\item \emph{Score.} Evaluate the assembled vine and its simplified background on the test observations.
\end{enumerate}
Fig~\ref{fig:ends}D draws steps 3 to 8 as scan, validation (steps 4 and 5), confirmation (step 6), test and score. When the pair and its modulator are specified in advance, as in the worked examples and the timing benchmark, the scan and selection steps are not needed. The worked examples use the true conditional ranks, so no background is fitted, and in the timing benchmark all estimators receive the same lower trees.

\subsection*{Estimating a three-cell change at fixed margins}\label{sec:pooledchange}
Pair-copula constructions also apply to discrete multivariate data~\cite{PanagiotelisCzadoJoe2012}. For spike indicators the two conditional pair distributions can be read directly from an eight-pattern table. With rest periods defined by the experiment, we estimate the shift between periods by conditioning on the observed margins.
A binary table identifies the probabilities of observed patterns, while many continuous copulas can agree on those probabilities~\cite{GenestNeslehova2007}. We work directly with the conditional odds ratio of the observed pair. For a three-cell pattern $x$, define $s(x)=+1$ if an odd number of cells participates and $-1$ otherwise. In a positive table with probabilities $p(x)$, Eq~\ref{eq:trio} equals $\sum_x s(x)\log p(x)$. Adding $a\,s(x)$ to the eight probabilities preserves total probability and all pair margins. Within the interval of positive tables the derivative of the three-way log odds with respect to $a$ is $\sum_x 1/p(x)>0$. At either end at least one probability goes to zero and the log odds diverges with opposite signs. The three-way log odds therefore parameterizes the one remaining degree of freedom. It is also the highest-order coefficient of a saturated binary log-linear model~\cite{Bartlett1935,Shimazaki2012}.

Let $A(x)$ and $B(x)$ be counts for a trio before and after the experience. Conditional on both sets of pairwise margins and on the combined count of pattern $(1,1,1)$, the admissible tables are $A-u s$ and $B+u s$ for integers $u$ that keep every count nonnegative. Writing $\delta=\eta_B-\eta_A$, their relative probabilities are
\begin{equation}\label{eq:shift}
 P_\delta(u)\ \propto\
 \frac{\exp(\delta u)}{\prod_x [A(x)-u s(x)]!\,[B(x)+u s(x)]!}.
\end{equation}
This conditional likelihood eliminates the nuisance margins and the baseline trio effect~\cite{Agresti1992,Zelen1971}. We multiply contributions across trios and strata under a common shift per class. Four strata group ripples by the number of other active pyramidal cells, cut at the rounded quartiles of that number over both rests. Trios in either class can share neurons, and a single ripple contributes to many trios. We therefore aggregate efficient scores by ripple to estimate the covariance of the contrast between the two classes. For a single trio's paired tables, the conditional likelihood under the stated sampling model is exact. Intervals for a class contrast additionally depend on pooling, variance estimation and the empirical calibration described in Section C of S1 Text.

\subsection*{Recordings, model comparisons and units of uncertainty}
We reanalyzed public CA1 recordings acquired during running and surrounding rest~\cite{GrosmarkBuzsaki2016,GrosmarkData,Tirole2022,TiroleData}. This study analyzed archived recordings and involved no new animal procedures. Grosmark and Buzsáki report approval by the Institutional Animal Care and Use Committee of New York University~\cite{GrosmarkBuzsaki2016}. Tirole and colleagues report UK Home Office approval under the Animals (Scientific Procedures) Act 1986~\cite{Tirole2022}. We estimated each cell's place field from its spikes and the animal's position during running, separately for each running direction. In an overlapping trio all three pairwise field correlations were at least 0.5. In a separate trio all were at most zero. We assigned trios to these classes before using the rest-period ripples to estimate their changes in association. The first dataset provided the original laboratory's non-REM sleep scoring, and we detected ripples in each hemisphere. In the independent dataset we detected ripples on one channel per session and defined stillness from running speed. Section C of S1 Text gives selection, detection, quality filters, replication rules and the ambiguity in the second dataset's animal labels.

For each rest, we estimated the distribution of replayed track stretches and their strengths from the recorded population. Given these latent variables, a cell fires with a probability determined by its independently measured place field and a fitted cell-specific factor. To test predictions for a trio we inferred replay from the other cells in that ripple. To score entire ripples we instead factorized the population probability into sequential Bernoulli probabilities in a fixed place-field order. For each cell, we started from its replay log odds given the responses of cells preceding it in that order. These are responses during the same ripple. We added indicators for active earlier cells, then the number of active earlier pairs and the counts of those pairs that complete each class of trio with the cell being predicted. Multiplying the conditional probabilities gives a normalized joint distribution for the ripple's participation pattern. A coefficient on a pair count is a third-cell modulation in this conditional predictor. It has a different scale from the marginal three-way contrast in Eq~\ref{eq:trio}.

We compared models on the same held-out ripples using joint log probabilities in nats. Five folds of consecutive blocks within each rest supplied uncertainty for predictive gains in these recordings. Animals supplied independent biological replication. The class contrasts were primary. The pairwise, state, replay, whole-ripple and timing analyses followed them. Some follow-up questions arose from the primary results. Table S11 in S1 Text specifies when each decision rule was set and identifies the retrospective comparisons.

 The released scripts compute the estimates and draw the schematics and data panels. We checked the reported values against saved outputs and reproduced the figures from their source data.

\section*{Data and code availability}
The first hippocampal cohort is available from DANDI (dandiset 000044, version 0.261106.0236)~\cite{GrosmarkData} and the independent cohort from Dryad (version 13)~\cite{TiroleData}. The MIT-licensed DVC library provides the study code in \href{https://github.com/KempnerInstitute/DVC/tree/vine-modulation-study-v7/projects/vine_modulation}{\texttt{vine-modulation-study-v7}}. The companion study's \mbox{DVC-smooth} and \mbox{DVC-switch} estimators and family-switch benchmark are in \href{https://github.com/KempnerInstitute/DVC/tree/edge-dynamics-study-v1/projects/edge_dynamics}{\texttt{edge-dynamics-study-v1}}~\cite{SafaaiMarinVargas2026DVC}. S1 Code includes the study export, both worked examples and the scripts that reproduce the figures and tables. S1 Data provides values, units and denominators for each figure. Section E of S1 Text lists the software versions and identifies the code and input data for each figure. \ifdefined\JournalEdition\else S1 Code and S1 Data accompany the arXiv source.\fi\ No archival DOI has been assigned to the software release yet.
\section*{Acknowledgments}
The author thanks the investigators who made the hippocampal recordings and accompanying behavioral data openly available.
\ifdefined\JournalEdition\else This work has been made possible in part by a gift from the Chan Zuckerberg Initiative Foundation to establish the Kempner Institute for the Study of Natural and Artificial Intelligence at Harvard University.\fi
\ifdefined\JournalEdition\else\clearpage\fi
\ifdefined\JournalEdition\else
\bibliographystyle{plos2025}
\bibliography{refs}
\clearpage
\fi
\fi
\ifdefined\JournalEdition\else
\section*{S1 Text. Dynamic vine estimation and hippocampal analyses}
\noindent\textit{Supporting information for \papertitle}\\
Houman Safaai

\setcounter{table}{0}
\renewcommand{\thetable}{S\arabic{table}}
\renewcommand{\theHtable}{S\arabic{table}}

\medskip
\noindent Section A defines the estimands, gives the fitting algorithm and lists the default settings (Table~\ref{tab:settings}). Section B covers timing on a known edge (Table~\ref{tab:estimators}), recovery in a 50-variable population (Table~\ref{tab:laws}) and comparisons with weighted moments (Table~\ref{tab:matchedforecast}). Section C gives the recordings, protocols, replication rules and the contrast across animals with its calibration (Tables~\ref{tab:recordings}--\ref{tab:marginchecks}). Section D describes the replay model, whole-population prediction and timing (Table~\ref{tab:countsensitivity}). Tables~\ref{tab:figuremap} and~\ref{tab:status} map each figure to its script and inputs and record when each analysis and its decision rule were fixed. Section E describes the software and figure data. The main article introduces the three estimands before the simulation and recording results.

\subsection*{A. Conditional edges and temporal estimation}
\paragraph{Overview.}
The background of \dvcmod{} follows the fixed C-vine construction and edgewise family-path optimization of \mbox{DVC-switch}~\cite{SafaaiMarinVargas2026DVC}. The population search adapts the training marginal transforms, includes rotated families and fixes the base switching penalty (Materials and methods). On a selected conditional edge, a Gaussian pair copula replaces the background family path. Its correlation depends on features of the conditioning variables, with one coefficient path for the baseline and one for each feature. Materials and methods gives the background fit, the trajectory objective and the eight steps that assemble the vine. This section gives the coordinates in which features are defined, how the order of a modulation differs from that of a log-density term, the conditions under which the coefficients are identified, the complete objective with its optional terms, the selection grid, the test of change and the default settings.

\paragraph{Coordinates and targets.}
Let $U_1,\ldots,U_d$ have continuous uniform margins and a positive copula density. In a C-vine with fixed root order $r_1,\ldots,r_d$, an edge joins $r_\ell$ to a later variable $j$, given the earlier roots $D=\{r_1,\ldots,r_{\ell-1}\}$. Write $W_{i\mid D}=F_{i\mid D}(U_i\mid U_D)$ for a conditional probability transform. The root innovations $z_\ell=\Phi^{-1}(W_{r_\ell\mid D})$ are independent standard normals under the true continuous law~\cite{Rosenblatt1952,Bedford2002,Aas2009}. Fitted lower edges estimate these transforms. Any proposed subset can be associated with the edge joining its last two members and a feature of its earlier members. This is an indexing property of the chosen order. The same distribution can have a different description in another root order.

Let $a,b$ be the normal scores of the two conditional transforms on one edge, and $r(z_D)=E[ab\mid z_D]$. Under the true coordinate distribution, a square-integrable $r$ has an orthogonal decomposition into a constant and centered components $r_M$ for subsets $M\subseteq D$~\cite{Hoeffding1948}. For nonempty $M$ and a product $h(z_M)=\prod_{m\in M}h_m(z_m)$ of centered features, conditional expectation and independence give
\[
 E[(ab-E[ab])h(z_M)]=E[r_M(z_M)h(z_M)].
\]
Any component with an extra coordinate integrates to zero over that coordinate. If a coordinate is missing, its centered factor in $h$ integrates to zero. This explains the screening statistic and its specificity under exact transforms. A feature orthogonal to the true modulation can miss it. Estimation errors in the transforms can also give spurious modulation.

\paragraph{Modulation order and log-density order.}
Modulation asks whether the copula of a conditional pair varies with the conditioning values. A log-density decomposition asks which subsets of variables contribute to the full log density \cite{GenestHronNeslehova2023}. The following examples show how the two definitions can lead to different conclusions for the same law. First, let $(X,Y,Z)$ have the density proportional to
\[
 \exp\bigl(-\tfrac12x^2-\tfrac12y^2-\tfrac12z^2+\theta xy-\tfrac12x^2z^2\bigr),\qquad 0<|\theta|<1 .
\]
Each term of its log density involves at most two variables. Given $Z=z$ the density of $(X,Y)$ is proportional to $\exp[-\tfrac12(1+z^2)x^2-\tfrac12y^2+\theta xy]$. This is a bivariate normal density whose precision matrix has diagonal $(1+z^2,1)$ and off-diagonal $-\theta$, positive definite because $\theta^2<1\le1+z^2$. Its integral over $(x,y)$ is at most $2\pi/\sqrt{1-\theta^2}$, so the joint density can be normalized. The conditional correlation of $X$ and $Y$ is therefore $\theta/\sqrt{1+z^2}$, and their conditional copula given $Z=z$ is Gaussian with this parameter. In a vine with root $Z$ the conditional edge $(X,Y\mid Z)$ is thus modulated, the magnitude of its correlation decreasing as $|z|$ grows, although the law has no log-density term in three variables.

The converse also fails. The multivariate Student $t$ distribution satisfies the simplifying assumption: the conditional copula of any pair given other variables is a bivariate $t$ copula whose correlation and degrees of freedom do not depend on the conditioning values~\cite{StoeberJoeCzado2013}, so none of its vine edges is modulated. Its log density, $-\tfrac12(\nu+d)\log(1+x^\top\Sigma^{-1}x/\nu)$ up to a constant, is not a sum of terms in at most two variables. For $d=3$ and $\Sigma=I$ its mixed derivative $\partial^3/\partial x_1\partial x_2\partial x_3$ equals $-8(\nu+3)x_1x_2x_3/(\nu+x^\top x)^3$, which is not identically zero. A joint density and its copula density differ by factors that each involve one variable, so both statements also hold for copula densities. Tests of the simplifying assumption therefore address modulation, not log-density order~\cite{KurzSpanhel2022}.

\paragraph{Parameters and identifiability.}
The association of a modulated Gaussian pair is
\[
 \rho_e(t,z)=\tanh\!\left[\operatorname{clip}\left(b_e(t)+
       \sum_p g_{ep}(t)f_{ep}(z),-L,L\right)\right],\qquad L=\operatorname{atanh}(0.98).
\]
The features are linear scores, centered quadratic scores $(z^2-1)/\sqrt{2}$ or products of two scores. Candidates may use vine innovations or marginal normal scores of the original variables, with the representation chosen on validation data. Original scores may be dependent. The order of a retained coefficient counts the two pair variables and its feature variables on the predictor scale. The nonlinear link can introduce additional components on the correlation scale. The baseline is the value of the predictor when all features equal zero, which may be a reference value rather than an observed combination. Where clipping is inactive, strict monotonicity implies that equal fitted correlations give equal linear predictors. A sufficient condition for identifying the coefficients within a window is a full-rank second-moment matrix for the intercept and features $(1,f_1,\ldots,f_K)$ on this part of the data. If a feature varies only between windows, its contribution can be absorbed into the free baseline of each window. Section B relates the modulation parameter to a weighted moment at an independent Gaussian edge.

\paragraph{Fitting the joint density.}
A simplified dynamic background uses independence, Gaussian, Student $t$, Frank and rotated or unrotated Clayton and Gumbel families. A discrete switching cost selects a family path for each pair (Materials and methods). With serial dependence the switching cost of an edge is multiplied by $(1+q)/(1-q)$, and every window in which the edge is not independent costs $[(1+q)/(1-q)-1]/\bar n$, where $q$ is the product of the lag-one autocorrelations of its two variables, at most 0.98, and $\bar n$ the mean number of training observations per window. The default root order starts with the variable whose mean absolute Kendall correlations with the others have the largest sum and then adds, one at a time, the variable with the largest such sum over the variables not yet placed. A scan proposes candidate features. For an edge with normal scores $a_i,b_i$ of the within-window ranks of its two conditional transforms and a feature $h_i$ centered within the window, the statistic of window $t$ is $Z_t=\sqrt{n_t}\,\bar m/s$, where $\bar m$ is the mean of $m_i=a_ib_ih_i$ and $s$ the standard deviation of $(a_ib_i-\overline{ab})h_i$; with serial dependence a Bartlett long-run variance replaces $s^2$. The scan statistic is the maximum of $|\sum_{t\in I}Z_t|/\sqrt{|I|}$ over runs $I$ of contiguous windows. A feature is a candidate if this maximum exceeds the $1-10^{-3}$ quantile of its distribution for independent standard normal $Z_t$, estimated from 20,000 simulated sequences, and at most the three strongest candidates are kept per edge. For a modulated edge, write $\ell_e$ for the sum of the Gaussian copula log likelihoods over all training observations. Let $\theta_0=b_e$ and $\theta_p=g_{ep}$ for $p>0$. Coefficient $p$ is active on a set of fitted segments $\mathcal{S}_p$, each a consecutive interval of windows. Outside those segments it is zero. The baseline is always active. Write $J_p$ for the number of active segments, $n_t$ for the training count in window $t$, and $\Delta^{q_p}$ for differences of order $q_p$ within a segment. We fit the paths by alternating updates to the following penalized negative log likelihood. The objective stated in the main article is its case $q_p=2$ and $\alpha=0$:
\[
\begin{aligned}
 -\ell_e
 &+\sum_{p=0}^K\lambda_p\sum_{S\in\mathcal{S}_p}\|\Delta^{q_p}\theta_{p,S}\|_2^2
 +\sum_{p=0}^K\kappa_p\bigl(J_p-\mathbf{1}_{p=0}\bigr)\\
 &+\alpha\sum_{p=1}^K\mathbf{1}_{J_p>0}
 +\gamma\sum_t n_t\sum_{p=1}^K\theta_p(t)^2 .
\end{aligned}
\]
Here $K$ is the number of candidate features. Smoothness $\lambda_p$ couples adjacent windows within a segment. Segment cost $\kappa_p$ allows a jump and charges for activating an episode. The first baseline segment is free. The optional inclusion cost $\alpha$ acts once per selected feature. In the 50-variable search $q_p=2$, $\alpha=0$ and the ridge coefficient $\gamma=10^{-3}$. Infinite smoothness constrains the segment to a polynomial of degree at most $q_p-1$. With the other paths fixed, dynamic programming solves the discrete update for one path under a local quadratic approximation~\cite{StorathKieferWeinmann2019}. The coefficients are refit by Fisher scoring with step halving. We accept a proposed segmentation only when refitting decreases the original penalized objective. Iteration stops when a sweep accepts no update or reaches the preset sweep limit.

Marginal ranks come from training data. For each variable, Kruskal--Wallis tests compare its values and their absolute deviations from the overall median across windows, each at level $0.05/(2d)$. If neither rejects, ranks are pooled over windows. Otherwise the values of each window are centered at its median and divided by half the distance between its 15.9\% and 84.1\% quantiles. If a $\chi^2$ test over eight equal-frequency classes, at level $0.05/d$, finds no difference in the shape of these standardized values across windows, they are ranked together; if it does, ranks are taken within each window. With serial dependence the tests use one observation per block.

Validation chooses the feature coordinates, the smoothness from $\bar n\times\{1,10,\ldots,10^5,\infty\}$ and the segment cost from $\{3,6,12,24\}$. The search first ties the values of the baseline and the modulation paths, then varies those of the modulation paths with the baseline's fixed, and then the baseline's; all modulation paths of an edge share one pair. An edge must improve on its baseline-only Gaussian fit and on the existing background family by at least two standard errors. A standard error is the standard deviation of the per-observation differences in held-out log density, or of their block means, divided by the square root of their number. We assemble the vine from lower to higher levels, recomputing each subsequent conditional transform.

A separate confirmation sample repeats the comparison with the background family, and the full vine must improve on the simplified vine. Because the pair factors are conditional copulas and their parameters depend only on earlier roots, the conditional-distribution recursion yields a normalized joint copula with uniform margins~\cite{Aas2009}. All prediction scores in the 50-variable search used a fourth sample reserved for that purpose.

\paragraph{Presence, change and multiplicity.}
For each retained term we compare its separately profiled window coefficients with a constant value while allowing other coefficients to vary. A tolerance of 5\% of the absolute precision-weighted mean shrinks departures toward that mean. The test statistic measures the precision-weighted improvement over a constant coefficient when fitting a piecewise-linear path, with a penalty of 6 for each additional segment. The test uses the confirmation observations.

To estimate sampling variation around a constant path, we draw 399 half-samples without replacement within each window, using blocks for serial data. On each draw we recompute ranks and refit a working sub-vine of at most eight variables (the pair, its modulators and the earlier variables on which its transforms depend) with independence and Gaussian pair copulas, calibrating the edge's two transforms by a quadratic regression on up to four conditioning coordinates. We then estimate the window coefficients by a score step from the fit with the tested coefficient constrained to be constant. If $\hat g_{bt}$ is the estimate from draw $b$ in window $t$, the reference uses $\hat g_{bt}-\overline{g}_{\cdot t}$, scaled for the sampling fraction. Centering within each window removes its estimated trajectory and retains sampling fluctuations. We apply the same segmentation criterion to those unshrunk fluctuations, estimating each reference precision from the other draws. For a positive observed gain, the reference $p$-value is one plus the number of draws with at least that gain, divided by 400.

The selection costs also account for serial correlation of the pair. For example, the products of two independent stationary first-order autoregressions with autocorrelations $\phi_1,\phi_2$ have lag-$k$ autocorrelation $(\phi_1\phi_2)^k$, giving the asymptotic variance inflation $(1+\phi_1\phi_2)/(1-\phi_1\phi_2)$ for their mean.

An orientation specifies which two variables in a retained subset form the pair and which variables supply its modulating feature. For a trio, each of its three variables can in turn serve as the modulator. Evidence for change must meet the criterion in the fitted orientation and in every alternative orientation supported by validation. Terms that share a pair must also meet the criterion in a joint fit of their modulators. We take the largest of the applicable $p$-values, then apply the Benjamini--Hochberg procedure across retained terms at nominal 0.05~\cite{BenjaminiHochberg1995}. The change test reuses the confirmation sample that decided retention. The calibration results therefore characterize this selection and testing procedure under the simulated laws. Screening has $O(d^3)$ third-order candidates and up to $O(d^4)$ fourth-order candidates. A change test is performed only for a retained term. Table~\ref{tab:settings} lists the defaults of the public \texttt{fit} function.

\begin{table}[htbp]\centering\footnotesize
\caption{\textbf{Default settings of the public \texttt{fit} function of \dvcmod{}.} Values are those of release \texttt{vine-modulation-study-v7}. Here $d$ is the number of variables, $\bar n$ the mean number of training observations per window and $r$ a lag-one autocorrelation.}\label{tab:settings}
\begin{tabularx}{\linewidth}{@{}>{\raggedright\arraybackslash}p{0.2\linewidth}>{\raggedright\arraybackslash}X@{}}
\toprule
Setting & Default \\
\midrule
Marginal ranks & Pooled over windows unless Kruskal--Wallis tests of location or spread reject at $0.05/(2d)$; then aligned by window median and scale unless a $\chi^2$ test of shape over eight classes rejects at $0.05/d$; otherwise ranks within windows \\\addlinespace[2pt]
Root order & Largest sum of mean absolute Kendall correlations first, then greedily among the variables not yet placed \\\addlinespace[2pt]
Background states & Independence, Gaussian, Student $t$ ($\nu$ from 2.5 to 40 on a grid), Frank, and Clayton and Gumbel in four rotations \\\addlinespace[2pt]
Background costs & Change of state $\sigma=0.05$; drift 0; activity 0. With serial dependence, $\sigma(1+q)/(1-q)$ and an activity cost $[(1+q)/(1-q)-1]/\bar n$ per edge, $q=\min(r_ir_j,0.98)$ \\\addlinespace[2pt]
Serial dependence & $r$ of each variable's normal scores from the training windows, set to 0 below 0.1 and capped at 0.99; blocks of $\lceil3(1+r)/(1-r)\rceil$ observations, at most an eighth of the smallest window, with $r=\sqrt{r_ir_j}$ for a pair \\\addlinespace[2pt]
Maximum order & 3 (single modulators); 4 adds products of two \\\addlinespace[2pt]
Features & Linear $z$ and quadratic $(z^2-1)/\sqrt2$ of vine innovations or of marginal normal scores, chosen on validation data. Optional bounded features $\sqrt3V$ and $\sqrt5(3V^2-1)/2$ with $V=2\Phi(z)-1$ \\\addlinespace[2pt]
Screening & Interval scan of studentized window statistics at level $10^{-3}$ per feature (null from 20,000 simulated sequences); at most 3 features per edge; Bartlett long-run variance with serial dependence \\\addlinespace[2pt]
Paths & Second differences; smoothness $\bar n\times\{1,10,\ldots,10^5,\infty\}$; segment cost $\{3,6,12,24\}$; one pair for the baseline and one for all modulation paths; ridge $\gamma=10^{-3}$; inclusion cost $\alpha=0$; $|\rho|\le0.98$; at most 12 sweeps \\\addlinespace[2pt]
Retention & Gain over the baseline-only fit of at least 2 standard errors on validation data; gain over the background state of at least 2 standard errors on validation and on confirmation data; the assembled vine must raise the mean confirmation log density \\\addlinespace[2pt]
Change test & Confirmation data; 399 half-samples; one-step estimates from the fit with the tested coefficient constant; piecewise-linear path with a penalty of 6 per additional segment; tolerance 5\% of the weighted mean; working sub-vines of at most 8 variables with independence and Gaussian pairs; alternative orientations included when a modulated fit is selected and improves the validation score by at least 2 standard errors; joint fits of terms sharing a pair with at most 4 modulators; Benjamini--Hochberg at 0.05 \\
\bottomrule
\end{tabularx}
\end{table}
\subsection*{B. Simulation designs and episode recovery}

\subsubsection*{Timing on a known edge}

\paragraph{Worked example and timing design.}
Fig 2 uses independent normal conditioning scores, a standard normal $X$, and $Y=\rho_t(z)X+\sqrt{1-\rho_t(z)^2}\,\epsilon$ for independent standard normal $\epsilon$. In the pair-change example the baseline moves from $-0.15$ to 0.55 during windows 5--8 of 12 and the modulation stays zero. The moving-baseline example has the same baseline path with a constant modulation of 0.42. In the reversal the baseline stays at zero and the modulation changes from 0.58 to $-0.58$ during windows 5--8. In the fourth-order example the feature is the product of two independent conditioning scores, with a coefficient of 0.6 during windows 5--8 and zero elsewhere. Separate sets per window supply 300 training, 300 validation and 1,000 test observations. For a Gaussian copula, conditional Kendall correlation is $2\arcsin(\rho)/\pi$.

The matched timing comparison in Fig 3A--C uses four variables in a C-vine with root order $(0,1,2,3)$ and 24 windows. The edge under study is $(2,3\mid0,1)$, a Gaussian conditional copula with Fisher-transformed correlation $b(t)+c(t)\zeta_0$, where $\zeta_0$ is the normal score of variable 0. In the two designs with changing surrounding pairs, $(0,1)$ is Gaussian with correlation 0.5; $(0,2)$ is Clayton with parameter 1 in windows 1--14 and Gumbel with parameter 1.5 afterwards, both with Kendall's $\tau=1/3$; $(0,3)$ is Gaussian with correlation 0.3 in windows 1--6 and 0.6 afterwards; $(1,2\mid0)$ is Gaussian with correlation 0.3; $(1,3\mid0)$ is Gaussian with correlation rising linearly from 0.1 to 0.4; and $b(t)=0.2+0.3\cdot\mathbf{1}\{5\le t\le19\}+0.1\sin\{2\pi(t-1)/24\}$. In the static design the first tree has Gaussian 0.5, Clayton 1 and Gaussian 0.45 edges, the second tree Gaussian 0.3 and 0.25 edges, and $b(t)=0.35$. The modulation $c(t)$ equals the strength, 0.3 or 0.6, in windows 9--16 for one episode and in windows 3--6, 11--14 and 19--22 for three recurring episodes, and zero elsewhere. Each design has 40 seeds per strength (980000 to 980039) at 100, 250 and 1,000 training observations per window, with as many validation observations and 1,000 test observations per window. Every arm receives the same within-window ranks and the same lower trees, a simplified switching vine with switching cost 0.08 and independence, Gaussian, Clayton, Gumbel and Frank states. Every arm models the edge as a Gaussian copula with four candidate features, $\zeta_0$, $(\zeta_0^2-1)/\sqrt2$, $\zeta_1$ and $\zeta_0\zeta_1$, of which only the first is planted. All arms were evaluated on the slope of the fitted Fisher-transformed association on the known conditioning score in 1,000 independent observations per window. A flat zero path selects no window. Rectangular plants make half of a path's peak a common support rule. This measure is distinct from asking which model coefficients are numerically zero. Table~\ref{tab:estimators} lists the estimators beside the switching background of \dvcmod{}. The switching and smooth comparators adapt the two earlier temporal models to a pair whose association can depend on a conditioning score. The windowwise switching comparator estimates the modulation within each window and selects a sequence of states across windows. The smooth comparator fits the baseline and modulation jointly across all windows, with a separate smoothness penalty for each. The generalized additive copula uses the covariate-dependent pair model of Vatter and Nagler~\cite{VatterNagler2018}. The reported fits use direct likelihood optimization for the additive copula and a finer smoothing grid for the smooth trajectory. These refinements followed the initial comparisons.

\begin{table}[htbp]\centering\footnotesize
\setlength{\tabcolsep}{3pt}
\caption{\textbf{The switching background and the estimators compared on a known edge.} The five estimators of the timing benchmark receive the same lower trees and conditional ranks and model the edge as a Gaussian copula with the same four candidate features. Labels in parentheses are those of Fig 3.}\label{tab:estimators}
\begin{tabularx}{\linewidth}{@{}>{\raggedright\arraybackslash}p{0.19\linewidth}>{\raggedright\arraybackslash}X>{\raggedright\arraybackslash}X>{\raggedright\arraybackslash}p{0.17\linewidth}@{}}
\toprule
Method & Within a window & Across windows & Where used \\
\midrule
\mbox{DVC-switch} in the companion study~\cite{SafaaiMarinVargas2026DVC} & Each candidate family fitted by likelihood & Dynamic programming over states with costs for a change of state, drift and activity, chosen on validation data among 12 settings & Family path of Fig 1C and of the worked-path table \\\addlinespace[2pt]
\mbox{DVC-switch} background of \dvcmod{} & Each candidate state fitted by maximum likelihood & Base change cost 0.05, with serial-dependence adjustments when needed. No drift cost (Materials and methods) & Step 2 of the 50-variable search; the lower trees of the timing benchmark use a change cost of 0.08 \\\addlinespace[2pt]
\dvcmod{} & No separate window fits & Baseline and feature paths fitted jointly over all windows, piecewise smooth with jumps, a feature path possibly zero; smoothness and segment costs chosen on validation data & Figs 1C, 2 and 3 \\\addlinespace[2pt]
Windowwise switching (Switching) & Coefficients of each feature alone and of all four, plus unmodulated independence and Gaussian states & Dynamic programming over these states with the 12 cost settings of \mbox{DVC-switch}, chosen on validation data & Fig 3A--C \\\addlinespace[2pt]
Smooth trajectory (Smooth vine) & No separate window fits & One smooth path per coefficient, without jumps; smoothness of the baseline and of the modulation chosen from $\bar n\times\{0.001,0.01,\ldots,10^5,\infty\}$ & Fig 3A--C \\\addlinespace[2pt]
Generalized additive copula (Additive copula) & No separate window fits & Copula parameter a smooth function of time and the conditioning score~\cite{VatterNagler2018}; form and time basis (4 to 24) chosen on validation data; penalized maximum likelihood & Fig 3A--C \\\addlinespace[2pt]
Segmented moment regression (Segmented moments) & Product of the two conditional normal scores regressed on the features, with a baseline per window & Regression coefficients pooled within contiguous segments chosen on training data; penalty chosen on validation data & Fig 3A--C \\
\bottomrule
\end{tabularx}
\end{table}

The secondary segmented-moment comparison used the same 720 datasets as the original timing study. To verify regeneration, we compared scores from the true coefficients and from separate window fits. Both matched the original scores to six decimal places in all 24 windows of every dataset. Moment regression fitted the cross-product of the two conditional normal scores. It allowed a different baseline in every window and pooled regression coefficients within contiguous segments. Training selected the segmentation for each candidate feature set and penalty. Validation selected among these fits and an unmodulated baseline. We applied the same half-peak criterion to all five estimates.

S1 Data includes paired outcomes for all 720 rectangular-episode datasets. Of the 240 datasets at each training size, \dvcmod{} recovered every window in 150, 211 and 240 at 100, 250 and 1,000 observations per window, the generalized additive copula in 94, 192 and 240, the windowwise switching fit in 83, 186 and 240, the smooth trajectory in 67, 173 and 240, and segmented moment regression in 121, 187 and 240. For paired differences we used 20,000 bootstrap draws, resampling matched datasets within each design and strength. \dvcmod{} improved exact recovery over the additive copula by 23 percentage points at 100 observations (95\% simulation interval 17 to 30), and by 8 points at 250 (3 to 13). \dvcmod{} improved on segmented moments by 12 percentage points at 100 observations (95\% interval 6 to 18) and 10 points at 250 (5 to 15). At 1,000 observations, all five methods recovered every tested episode. These intervals characterize simulation variation within the six design--strength combinations. In the designs without a jump in the modulation (a constant modulation and a gradual rise, with changing or static surrounding pairs; 240 datasets per training size), the additive copula fitted by maximum likelihood and the smooth-only trajectory estimated the modulation about as accurately as \dvcmod{}. The root-mean-square error of the fitted modulation on the correlation scale at 100, 250 and 1,000 observations per window was 0.046, 0.030 and 0.016 for the additive copula against 0.048, 0.030 and 0.015 for \dvcmod{}. With only the true feature offered, it was 0.044, 0.028 and 0.014 for the smooth trajectory against 0.047, 0.030 and 0.015.

\subsubsection*{Search in a 50-variable population}

\paragraph{Search with unknown participants and change times.}
The estimator, fixed before the datasets were generated, was evaluated on three planted datasets and one control for each of eight laws at two sample sizes (seeds 990000 to 990003). All laws share one pairwise structure over 12 windows. The 50 variables form five blocks of a hub and nine leaves, numbered from zero, with each hub first. Each leaf follows its hub through a pair copula whose family depends on the block (Clayton, Gumbel, Student $t$ with 4 degrees of freedom, Gaussian, Frank) and whose Kendall's $\tau$ is 0.25 or 0.35. The hubs form a Gaussian chain whose correlation rises from 0.4 to 0.6 at window 4, and the leaves of the second block strengthen by 0.15 in Kendall's $\tau$ from window 7. In the hub-modulator and changing-link laws the leaves of the second and fourth blocks strengthen instead, by 0.30. A planted term couples the parts of two leaves that this pairwise structure leaves unexplained, through a Gaussian copula whose Fisher-transformed correlation is $c(t)$ times a feature of the modulator's normal score $z$, or of two scores for fourth order; the Clayton-pair law uses a Clayton copula instead (Table~\ref{tab:laws}). Here $c(t)=0.6$ during an episode or throughout for a persistent term, and $c(t)=0.6\,(t-1)/11$ for a gradual term. Table~\ref{tab:laws} gives the laws, their labels in Fig 3E and the planted terms per dataset. Training, validation and confirmation samples each contained 300 or 1,000 observations per window. The test sample contained 1,000. In the serial-data law the variables of the five blocks follow first-order autoregressions with coefficients 0.95, 0.95, 0.6, 0.3 and 0, one series runs through all windows, and each window is cut in time order into the four roles with gaps of 25 observations. Episodes occupied windows 5--8, except that the two episodes per dataset of the serial-data law whose modulator is the hub of the pair's block occupied windows 7--10. A retained term, a declaration of change and exact localization are separate endpoints, and Fig 3E requires all three. The prespecified endpoints assessed retention and detection of change by law. We subsequently required exact localization as well. Of the 138 abrupt third-order episodes, 115 were retained, 113 were retained and declared changing, 105 were retained with exactly the planted windows and 104 met all three endpoints. The six gradual terms of the serial-data law were all retained and declared changing, and four had exactly the planted windows. Of the 192 persistent planted third-order terms, 177 were retained.

\begin{table}[htbp]\centering\footnotesize
\setlength{\tabcolsep}{3pt}
\caption{\textbf{Laws of the 50-variable search.} Each law has three planted datasets and one control at each of 300 and 1,000 observations per window. The coefficient $c$ of a planted term is 0.6 on the Fisher scale and $z$ is the modulator's normal score. Recovered counts planted episodes with the correct subset, a declared change and every active window, over both sample sizes, as in Fig 3E.}\label{tab:laws}
\begin{tabularx}{\linewidth}{@{}>{\raggedright\arraybackslash}p{0.15\linewidth}>{\raggedright\arraybackslash}X>{\raggedright\arraybackslash}p{0.29\linewidth}r@{}}
\toprule
Label in Fig 3E & How the term enters & Planted terms per dataset & Recovered \\
\midrule
Clayton pair & The pair follows a Clayton copula with Kendall's $\tau=0.3+0.25\tanh(cz)$ & 3 episodes, 3 persistent & 7/18 \\\addlinespace[2pt]
Changing links & Gaussian coupling $cz$; each modulator is a leaf whose link to its hub strengthens by 0.30; pairs in unchanging blocks & 2 episodes, 6 persistent & 12/12 \\\addlinespace[2pt]
Hub modulator & Gaussian coupling $cz$, with $z$ the score of a hub whose leaves strengthen by 0.30; pairs in unchanging blocks & 2 episodes, 4 persistent & 12/12 \\\addlinespace[2pt]
Serial data & Gaussian coupling $cz$; autoregressive observations & 3 episodes among leaves, 2 episodes modulated by the hub of the pair's block, 2 persistent, 1 gradual & 23/30 \\\addlinespace[2pt]
Threshold & Gaussian coupling $0.75\,c\,\mathrm{sign}(z)$ & 3 episodes, 3 persistent & 17/18 \\\addlinespace[2pt]
Two modulators & Gaussian coupling $cz_1+cz_2$ & 2 pairs with two episode terms, 1 pair with two persistent terms, 1 episode, 1 persistent & 26/30 \\\addlinespace[2pt]
U-shaped & Gaussian coupling $c(z^2-1)/\sqrt2$ & 3 episodes, 3 persistent & 7/18 \\\addlinespace[2pt]
Fourth order & Gaussian coupling $cz_1z_2$ during an episode, beside a persistent term $cz_1$ on the same pair & 4 fourth-order episodes, 8 persistent triples & 4/24 \\\addlinespace[2pt]
Without triples & As fourth order without any persistent triple; fresh seeds & 4 fourth-order episodes & 20/24 \\
\bottomrule
\end{tabularx}
\end{table}

In the U-shaped law 13 of the 36 planted terms were retained (7 of 18 changing and 6 of 18 constant), all of them terms whose modulator preceded its pair in the root order. All 48 planted datasets nevertheless gained held-out log density relative to the simplified vine. No modulated term was retained in the 16 unplanted controls. In 28 of the 48 planted datasets the fit retained 75 terms beyond the planted subsets, and none of these extra terms was declared changing. The change test classified one of 192 constant planted third-order terms as changing. Several terms can belong to one dataset. Generation and fitting took 2 to 108 minutes per 50-variable dataset on 16 CPU cores (median 5).

\paragraph{Fourth-order episodes without constant triples.}
In the search every fourth-order episode came from one law, in which each episode shared its pair and one modulator with a constant third-order term. The law also included four other constant triples. Only 4 of its 24 fourth-order episodes met all three endpoints. To separate the order of an episode from this design, we removed every constant third-order term from that law, kept the pairwise structure, the planted pairs and modulators, the episode, its strength and the sampler unchanged, and ran the search's fixed estimator with identical settings on three datasets with modulation and one control at each training size, using independent random seeds. We specified the design, expected outcomes and decision criterion before generating the new datasets. Without the triples, 20 of 24 fourth-order episodes were retained, declared changing and recovered in every active window (8 of 12 at 300 observations per window and 12 of 12 at 1,000). On the original seeds, 19 of 24 episodes met all three endpoints without the constant triples and 4 of 24 with them. Removing the triples increased recovery in each of the three matched populations at each sample size. Across both sizes the gains were five, four and six additional episodes for the three seeds. Four episodes share each fitted population, so we describe recovery by dataset as well as by episode. With persistent triples present, tests in the fitted vine orientation were usually significant. Support was weaker after including the constant term on the same pair, testing other orientations and adjusting for the larger set of retained terms. No unplanted term was declared changing, and the assembled vine improved held-out log density over the simplified vine in every planted dataset. These simulations examined one strength, one episode interval and one pairwise structure.

\paragraph{Worked paths for the switching background and modulation.}
The family path in the worked example comes from the family-switch benchmark in the edge-dynamics study by Safaai and Marin Vargas~\cite{SafaaiMarinVargas2026DVC}. Its law is a five-variable star with root order $0,1,2,3,4$ over 24 windows. Each leaf is joined to the root by a Clayton copula in windows 1--12 and by a Gumbel copula in windows 13--24, both with Kendall's $\tau=0.4$, so joint extremes move from the lower to the upper tail while rank association stays fixed. Each dataset has 100 or 250 training observations per window, a validation set of the same size and 1,000 test observations per window. Validation data chose between DVC-smooth and DVC-switch and among 12 settings of the DVC-switch costs: a change of state 0.02, 0.08 or 0.2, drift 0 or 0.02, and activity 0 or 0.02. We show the validation-selected DVC-switch fit on the first edge in the first tree of the first dataset at 100 training observations per window (seed 910001). S1 Code holds the fitted path with the checksums of its source files (\path{figures/evidence/fitted_path_examples.json}). The modulation paths come from the 50-variable step-modulation dataset used for the independent software reproduction (seed 990001, 300 training observations per window). We report the first planted persistent trio in simulator order and the confirmed changing trio with the lexicographically smallest sorted variable IDs. All three planted episodes on this dataset had the correct fitted active windows, and two passed the test of change. Variable IDs retain the simulator's numbering from zero. Each time window is numbered from one.

\subsubsection*{Moments, bounded features and the score}
Consider a Gaussian vine edge with conditional normal scores $x$ and $y$ and Fisher-transformed correlation $\operatorname{atanh}(\rho)=b+g\,h(z)$. Here $b$ is the pair baseline and $g$ is the coefficient of the modulating feature $h$. At independence ($b=g=0$), the derivative of the log-copula density with respect to $g$ is $h(z)xy$. Averaging this weighted cross-product therefore measures the local evidence for modulation. Away from independence the likelihood score also depends on the fitted baseline. The following comparisons ask which features reveal a reversal, how well each method dates it and whether the change improves prediction on independent observations. In them the likelihood fit is the edge fit of \dvcmod{}, the expanded likelihood fit is the same fit with bounded features available, and the likelihood detector dates a change with that fit; the moment detector and the moment fits use the weighted cross-product.

\paragraph{A reversal invisible to the ordinary third moment.}
With the trio and its modulator supplied, we studied a reversal that is invisible to all three pair distributions at a fixed baseline and to the ordinary third moment. Given a standard normal modulator $Z$, the target pair was conditionally Gaussian with Fisher-transformed correlation $b_t+g_t H(Z)$, where $H(Z)=4\Phi(|Z|)-3$. Here $\Phi$ is the standard normal distribution function. The sign of $g_t$ reverses at one of five unknown boundaries across eight windows. The pair law at a fixed $b_t$ is unchanged because $H$ and $-H$ have the same distribution. Because the modulation is even in $Z$, the ordinary third moment is zero on both sides of the reversal. In the initial 40-replicate comparison, a detector based on the ordinary third moment found no supported exact dates. Adding a squared conditioning score gave the moment detector 38 and 40 supported dates at 100 and 300 observations per window. The original likelihood fit gave 26 and 31. Both used independent observations for support. The moment detector evaluated the weighted cross-product and the likelihood detector evaluated the conditional density.

The planted effect approaches a finite limit in the tails of $Z$, while $Z^2$ keeps growing. This mismatch matters even with known margins. At zero baseline and modulation amplitude 0.9, the likelihood-optimal normal-score quadratic had excess Brier loss of 0.00237 above the true joint-event probability. With a quadratic in the conditioning percentile this fell to 0.00033. The corresponding moment losses were 0.00148 and 0.00032. Both fits recovered the true probability to numerical precision when given the generating function.

\paragraph{Estimating a change time and predicting a joint event.}
We retained the two original conditioning features and added two bounded alternatives to each estimator. With $U=\Phi(Z)$ and $V=2U-1$, they are $\sqrt{3}V$ and $\sqrt{5}(3V^2-1)/2$. Each has zero mean and unit variance for uniform $U$. We specified the extension after the initial comparison and fixed its evaluation before drawing fresh samples. Both estimators used the same training-only lower-tree transforms, candidate features and boundaries. We simulated the folded-percentile reversal above, its analogue in a mixture of Clayton and reflected Clayton pairs, and a smooth step-like modulation of a Gaussian pair. Each law had a moving-pair control, persistent modulation and a reversal. There were 80 replicates per law, condition and sample size (1,440 datasets).

The event was that both pair members exceeded their conditional medians. Each fit supplied a conditional Gaussian correlation and hence a probability for this event. Feature and boundary selection for forecasts used validation Brier loss, the mean squared error of the event probability. Independent observations then scored the forecasts. Dating used each detector's validation and held-out statistic, with 100 or 300 held-out observations per window. Event scores used 1,200. For the original Gaussian reversal the expanded likelihood fit and shape-aware moments both dated all changes. The original likelihood fit dated 52 and 68 on the same 80 draws at each size. The earlier, separate 960-dataset forecast comparison with normal-score features favored moments on that reversal. With the expanded features the direction reversed. On the step-like reversal at the larger size, moments gave more accurate event probabilities even though both estimators dated every change (Table~\ref{tab:matchedforecast}).

We also asked how much of the forecast difference arose from allowing change. For each estimator we measured the reduction in Brier loss from allowing a boundary, then compared this reduction between the two estimators on reversals and subtracted the same difference on persistent controls. No law had positive lower confidence limits for both this contrast and the direct forecast gain at both sample sizes. Across the control cells, the expanded likelihood fit called at most two changes in 80 replicates. S1 Data gives the individual comparisons, including the earlier feature set.

\begin{table}[htbp]\centering\small
\setlength{\tabcolsep}{4pt}
\caption{\textbf{Change times and event forecasts with bounded features available.} Date counts give exact, independently supported boundaries for likelihood (L) and moments (M), each out of 80 reversals. Direct gain is the changing moment model's Brier loss minus the changing likelihood model's loss. Change-specific gain compares the benefit of allowing change in reversal and persistent conditions. Gains are in thousandths of a Brier point, with paired 95\% bootstrap intervals.}\label{tab:matchedforecast}
\begin{tabular}{lrccc}\hline
Conditional law & $n$ & Dates (L, M) & Direct gain & Change-specific gain\\\hline
Gaussian, folded & 100 & 80, 80 & $0.28\ [0.12,0.45]$ & $0.24\ [-0.02,0.50]$\\
Gaussian, folded & 300 & 80, 80 & $0.05\ [0.03,0.08]$ & $0.02\ [-0.03,0.07]$\\
Clayton mixture & 100 & 54, 59 & $0.23\ [0.08,0.39]$ & $0.20\ [0.04,0.37]$\\
Clayton mixture & 300 & 79, 79 & $0.01\ [-0.04,0.05]$ & $-0.01\ [-0.06,0.04]$\\
Gaussian, step-like & 100 & 80, 80 & $0.19\ [-0.03,0.43]$ & $-0.11\ [-0.42,0.20]$\\
Gaussian, step-like & 300 & 80, 80 & $-0.25\ [-0.39,-0.09]$ & $-0.62\ [-0.89,-0.36]$\\\hline
\end{tabular}
\end{table}

\paragraph{Transfer to the timing benchmark.}
We repeated the 720 known-edge fits of Fig 3 with the percentile representation available to both estimators. Training fitted each representation over the same temporal penalties. Validation selected the representation and penalty, and the original half-peak rule scored the path. At 100 observations per window the likelihood fit recovered 157 of 240 datasets with this choice, compared with 150 using the original features alone. Thirteen datasets gained an exact localization and six lost one. At 250 observations, two previously exact paths no longer matched all active windows (209 versus 211 exact datasets). Both feature sets recovered all 240 at 1,000 observations. Segmented moments recovered 123, 189 and 240 with the added choice. The prespecified criterion for changing the default required at least as many exact localizations at each training size. Fig 3 consequently reports the original feature representation.

\paragraph{Bounded percentile features in the population vine.}
We repeated all 64 datasets in the 50-variable search and all 14 isolated-quartet datasets, including the matched-seed check. At screening, a bounded feature and its normal-score counterpart competed for the same slot on an edge. Validation, change testing and the fourth-order product followed the original procedure. Exact recovery required the correct subset, a change declaration and every active window. In the 64-dataset benchmark the expanded fit recovered 105 of 138 third-order episodes and 6 of 24 fourth-order episodes, compared with 104 and 4 for the original fit. It retained 90 unplanted terms across these datasets, compared with 75 originally. Neither feature set yielded a change declaration for any of these terms. Both declared one of 192 constant planted terms changing and retained no term in the 16 unplanted controls. Both recovered 7 of 18 changing trios in the U-shaped law. Allowing a bounded response helped when the modulator was supplied, but the search still had to find an informative orientation.

When the constant triples were removed, the original and expanded fits each recovered 20 of 24 isolated quartets on the fresh seeds and 19 of 24 on the matched seeds. One of the two fresh control datasets retained an extra term with each feature set, and neither fit declared a change. S1 Data lists all fitted datasets, planted subsets and paired decisions. The additional features are available for use when saturation is plausible.

\paragraph{Common confirmation in a blind search.}
In a separate set of simulations, one trio among 50 variables reversed its modulation at an unknown boundary. The modulation was linear in the conditioning score on the Fisher scale, so the signed third moment carried information about the direction of change. Each simulated population had 64 blocks of 20 spatial samples. Pairwise dependence changed over time, activity varied with position, and successive samples within a block were correlated. We assigned whole blocks to training, validation and testing. On training blocks all methods used the same signed-moment statistic to shortlist eight of the 19,600 possible trios. On validation blocks they nominated a trio and boundary by conditional likelihood, a symmetric third moment or a cross-product weighted by a candidate modulating feature. We then applied an identical test to each nomination. At a given trio and boundary, the same validation fit chose the edge orientation and feature for all methods. Confirmation required positive lower 95\% limits for held-out log-density gains over both absent and persistent modulation, treating each held-out block as one observation for calculating the standard error. A separate comparison applied the same signed third-moment test to every nomination. We reproduced the original 20 populations per condition and evaluated 40 new ones per condition.

On the new strong reversals, the expanded likelihood and the two moment methods nominated the correct trio and time in 36, 39 and 39 of 40 populations, respectively. Common density confirmation supported 23, 24 and 24 of those exact nominations. For weak reversals the counts were 22, 29 and 33 at nomination, falling to 4, 3 and 4 after density confirmation. Of the 33 weak reversals correctly nominated by the weighted moment, 26 had a positive average log-density gain over both simpler models, but only four had positive lower limits across the 16 held-out blocks. Under the common moment test, 16, 19 and 20 weak reversals had supported exact dates. No nomination method passed density confirmation on any of the 40 moving-pair or 40 persistent controls. A trio and its change time could thus be identified even when the predictive gain on independent blocks remained uncertain. This blind search tested signed, linear modulation. The reversal with a zero ordinary third moment was tested only with its trio and modulator supplied. Whether the signed shortlist can recover that reversal in a blind search remains untested. The S1 Code driver \texttt{state\_shift/blind\_transfer.py} reproduces the nomination and confirmation comparison. Fig 3 uses the population vine's edgewise search described in Section A.

\subsection*{C. Ripple participation and the class contrast}
\paragraph{Cohort selection and ripple detection.}
The first dataset contains eight sessions from four rats, recorded bilaterally in dorsal CA1~\cite{GrosmarkBuzsaki2016,GrosmarkData}. We used the original laboratory's non-REM labels. For each hemisphere a CA1 channel was filtered at 130--200 Hz. Power was smoothed over 11 samples and standardized over the session's non-REM sleep. Ripple edges crossed two standard deviations and peaks exceeded five. Events less than 30 ms apart were merged, and durations of 20--500 ms were accepted. We required pyramidal-cell firing to be at least threefold higher during detected ripples than during the remaining non-REM period and the ripple rate in REM to be at most 40\% of its non-REM rate. Within overlapping 100-ms participation windows we retained the higher peak. Cells were scored against ripples in their own hemisphere.

The independent dataset contains hippocampal recordings from rats that ran on two novel tracks with periods in a rest pot before and after running~\cite{Tirole2022,TiroleData}. We verified the release checksums and matched spike, position and field-potential files to obtain nine distinct sessions from five rats. We compared the first stay in the pot with the first stay of at least 30 minutes following the second track. Ripple-channel power was standardized over stillness (speed below 4 cm/s) in both rests. Putative pyramidal cells had mean session rate below 5 spikes/s and at least 100 spikes. Because the release does not identify the visual-cortex tetrodes in two rats, we retained tetrodes with at least a twofold increase of putative pyramidal-cell firing during ripples and required a threefold increase for the retained units together. These choices define the population to which the result applies. Table~\ref{tab:recordings} lists the place cells and ripples of every recording in the whole-ripple analyses; the class contrasts use the same ripples. Buddy's single hemisphere, with 12 place cells, entered only the pair term.

\begin{table}[htbp]\centering\footnotesize
\caption{\textbf{Recordings.} Place cells and ripples before and after the experience in each recording. First-cohort recordings are hemispheres, by session date; independent-cohort recordings are sessions, listed by their spike-file labels under the corrected animal identities.}\label{tab:recordings}
\begin{tabular}{@{}llrrr@{}}\toprule
Animal & Recording & Place cells & Ripples before & Ripples after \\\midrule
Achilles & 25 Oct 2013, left & 34 & 2,974 & 1,908 \\
 & 25 Oct 2013, right & 33 & 2,879 & 1,907 \\
 & 1 Nov 2013, left & 34 & 1,816 & 1,884 \\
 & 1 Nov 2013, right & 41 & 1,813 & 1,821 \\
Cicero & 1 Sep 2014, left & 10 & 1,778 & 2,157 \\
 & 1 Sep 2014, right & 9 & 1,973 & 2,175 \\
 & 10 Sep 2014, left & 13 & 1,721 & 3,308 \\
 & 10 Sep 2014, right & 30 & 1,794 & 3,385 \\
 & 17 Sep 2014, left & 12 & 1,899 & 2,282 \\
 & 17 Sep 2014, right & 19 & 1,883 & 2,327 \\
Gatsby & 2 Aug 2013, left & 13 & 2,036 & 1,313 \\
 & 2 Aug 2013, right & 16 & 1,974 & 1,435 \\
 & 28 Aug 2013, left & 30 & 2,010 & 2,798 \\
Rat 1 & RAT1or4\_SESS & 32 & 128 & 2,357 \\
Rat 2 & RAT2\_SESS1 & 71 & 625 & 1,643 \\
 & RAT2\_SESS2 & 41 & 414 & 1,016 \\
Rat 3 & RAT3\_SESS1 & 84 & 684 & 1,650 \\
 & RAT3\_SESS2 & 96 & 154 & 1,489 \\
Rat 4 & RAT1\_SESS1 & 29 & 403 & 1,116 \\
 & RAT4\_SESS2 & 43 & 345 & 2,086 \\
Rat 5 & RAT5\_SESS1 & 67 & 531 & 1,042 \\
 & RAT5\_SESS2 & 76 & 725 & 1,028 \\
\bottomrule\end{tabular}
\end{table}

\paragraph{Place fields and class membership.}
Running required speed above 5 cm/s. We estimated a map for each direction on the linearized track in 4-cm bins, smoothing over 1.5 bins. Place cells required at least 50 spikes in a direction, a peak rate of 1 spike/s and spatial information of at least 0.25 bits/spike. All three pairwise map correlations in an overlapping trio were at least 0.5. Separate trios had correlations at most zero. Membership was fixed from running before the joint activity of these cells in ripples was examined. We stratified ripple counts by the number of other participating pyramidal cells, in four strata cut at the rounded quartiles of that number over both rests. Within each stratum the binary-table likelihood conditions on the observed lower-order margins, permits a different underlying association for each trio and pools its temporal shift within a class. Table~\ref{tab:hippocampus} counts the overlapping pairs and trios. The separate classes held 1,428 pairs and 5,051 trios in Achilles, 491 and 1,033 in Cicero, 37 and 36 in Buddy and 353 and 826 in Gatsby, and 11,717 pairs and 111,862 trios in the independent cohort (rat 1, 337 and 1,402; rat 2, 2,178 and 18,041; rat 3, 5,164 and 60,263; rat 4, 819 and 3,362; rat 5, 3,219 and 28,794).

\paragraph{Cohort decisions.}
We used Gatsby to develop the analysis and reserved Achilles, Buddy and Cicero for evaluation. Buddy supplied only four overlapping trios and was excluded from the three-way comparison before the contrast was estimated. The rule required an absolute change of at least 0.05 and an interval excluding zero in Achilles and Cicero pooled, with agreement in sign. Replication within this cohort additionally required an interval excluding zero in each animal. The pooled rule held, but the within-cohort replication rule did not. Achilles's three-way contrast was 0.23 and 0.17 log units in its two sessions (0.20 together), Cicero's 0.04 (95\% interval $-0.09$ to 0.17) and the development animal Gatsby's $-0.04$ (Table~\ref{tab:hippocampus}). A pre-rest half-versus-half contrast assessed excess variability. The root-mean-square standardized pair contrast exceeded the threshold of 1.5, so pair standard errors were multiplied by 1.79 for the reserved animals. The same check in the development animal gave its own factor of 1.7 for Gatsby's pair standard errors. Three-way standard errors did not require this further adjustment.

The independent-cohort rule required an overlapping-minus-separate shift of at least 0.05 with a positive lower confidence bound, and a positive point estimate in at least four of five animals under either prespecified assignment of an ambiguously labeled session. The published animal/session listing and field-potential identities subsequently supported reassigning two sessions relative to their spike-file labels. The figure uses this corrected identity. Under both assignments, at least four of five rats had positive estimates. With one animal removed at a time the pooled estimate ranged from 0.25 to 0.46. The pooled interval quantifies uncertainty for the class contrast in these recordings. Rat 3 supplied about 65\% of the information for overlapping trios, whereas Rat 1 supplied less than 1\%.

\paragraph{The contrast across animals.}
The pooled intervals describe the recorded animals. To describe the animals as a sample from a population, we fitted a normal random-effects model to the per-animal estimates and their standard errors in Table~\ref{tab:hippocampus}, estimating the between-animal variance by restricted maximum likelihood, with modified Hartung--Knapp--Sidik--Jonkman intervals for the mean on $k-1$ degrees of freedom. The modification floors the estimated variance of the mean at the inverse sum of the random-effects weights~\cite{RoverKnappFriede2015}. For a new animal we combined this variance with the estimated between-animal variance and used a $t$ quantile on $k-2$ degrees of freedom~\cite{HigginsThompsonSpiegelhalter2009} (Table~\ref{tab:animals}). For the independent cohort's three-way contrast, the between-animal standard deviation was 0.13 log units, the mean across animals 0.34 (95\% interval 0.07 to 0.61) and the prediction interval for a new animal $-0.18$ to 0.86. Weighting the five rats equally gave a mean of 0.21 and a median of 0.25. With only two testable animals, the first cohort alone cannot support the prediction interval for a new animal. Across the seven testable animals of both cohorts the mean was 0.24 (0.06 to 0.42), and with the development animal 0.20 (0.02 to 0.38). This analysis was added after the main results; it describes the estimates and carries no decision rule.
\paragraph{Operating characteristics and deviations.}
In simulations matched to the first cohort, five of seven prespecified calibration criteria were met. In simulations built on one recorded session, the largest drift without a planted change was 0.037 against a bound of 0.03. The largest ratio of estimated to empirical standard error was 1.22 against a bound of 1.20. Simulated participation was within 0.015 of the recorded rates. Under constant modulation, rejection rates were at most 9\% of hemispheres in each condition and 6.5\% per scenario, and the design effect lay between 1 and 2.2. On the strongest template, the larger planted shift was detected in at least 60\% of hemispheres with 60 overlapping trios and 85\% with 224 or 660. The control class showed no significant change in scenarios with a planted shift. After these simulations and before estimating the contrasts in the recordings, we specified the minimum effect size and the exclusion for too few overlapping trios described above. In the independent-cohort simulations the interval excluded zero in 10\% of cohorts with changing pair couplings against an 8\% bound. Before examining the observed contrast, we specified a factor of 1.11 for the three-way standard errors. Table~\ref{tab:marginchecks} keeps the original calibration simulations, with and without that factor, as its initial series, beside an independent set of simulations (the fresh series). In the independent set, 17 of 200 adjusted intervals excluded zero (8.5\%, Wilson 95\% interval 5.4--13.2\%). Eight of the 200 met the full replication rule, which also requires an effect of sufficient size and agreement across animals. These results measure different decisions.

\paragraph{The marginal target in the changing-pair control.}
The simulator's direct coupling is conditional on the rest of the population. The fitted trio statistic averages over other cells within activity strata, so its marginal target can shift when surrounding pairs change. The simulator also matches each rest's cell participation rates and population activity, so this comparison does not isolate the contribution of changing pairs. After the finite-sample comparison, we kept the nine session-specific generating laws fixed and generated independent ripples at 256 times their recorded exposures (4,463,616 ripples). We pooled counts within each trio and stratum before fitting the original paired-table likelihood. The marginal contrast was $+0.0262$ log units (Monte Carlo standard error 0.0034 from eight disjoint 32-fold batches using the pooled activity cut points). The two 128-fold estimates were 0.0277 and 0.0247. The mean from the earlier 200 original-size cohorts exceeded the 256-fold estimate by 0.0080 (Monte Carlo standard error 0.0054). In a descriptive check, 10 of their 200 adjusted intervals excluded the independently estimated target (5.0\%, Wilson interval 2.7--9.0\%). This calculation distinguishes a marginal shift induced by the simulated population from error in estimating that shift. Its magnitude applies to the specified nine laws and cannot be used to adjust the recorded contrast.

\paragraph{Temporal dependence among ripples.}
We recomputed the covariance of the two class shifts after summing their score contributions within sleep bouts in the first cohort and five-minute blocks in the independent cohort. For Achilles the 95\% interval was 0.119 to 0.283 by bout and 0.122 to 0.280 by ripple. For the two eligible first-cohort rats pooled, the corresponding intervals were 0.091 to 0.230 and 0.093 to 0.227. For the independent cohort, applying the same 1.11 factor to both standard errors gave 0.183 to 0.408 by block and 0.183 to 0.409 by ripple. The choice of clustering unit had little effect on uncertainty within these recordings. Inference across animals is addressed separately above. No individual trio showed a significant change in the independent cohort after adjustment for multiplicity.

\begin{table}[htbp]\centering\small
\caption{\textbf{Within-animal class contrasts.} The second and third columns count the overlapping pairs and trios. Differences are rest after minus rest before, overlapping minus separate classes, on the log odds ratio scale for the pair term and the three-way log odds scale for the three-way term; intervals are $\pm1.96$ standard errors. Standard errors include the cohort adjustments described above: pair standard errors multiplied by 1.79 in the reserved animals of the first cohort and by 1.7 for Gatsby, and three-way standard errors multiplied by 1.11 in the independent cohort. Pooled rows estimate one shift per class from all trios of the animals named. Gatsby was the development animal, and Buddy had too few overlapping trios for the three-way term. Animal identities follow the original publications.}
\label{tab:hippocampus}
\begin{tabular}{lrrrrr}\toprule
 & \multicolumn{2}{c}{Overlapping} & Pair term & \multicolumn{2}{c}{Three-way term} \\
Animal & pairs & trios & difference (SE) & difference (SE) & 95\% interval \\\midrule
\emph{First cohort} & & & & & \\
Achilles (2 sessions) & 264 & 250 & $+0.184$ (0.031) & $+0.201$ (0.040) & $+0.122$ to $+0.280$ \\
Cicero (3) & 117 & 89 & $+0.010$ (0.039) & $+0.041$ (0.066) & $-0.088$ to $+0.171$ \\
Buddy (1) & 8 & 4 & $-0.204$ (0.216) & not used &  \\
Achilles and Cicero & 381 & 339 & $+0.127$ (0.024) & $+0.160$ (0.034) & $+0.093$ to $+0.227$ \\
Gatsby, development (2) & 83 & 42 & $+0.109$ (0.049) & $-0.044$ (0.094) & $-0.228$ to $+0.139$ \\
\emph{Independent cohort} & & & & & \\
Rat 1 (1 session) & 50 & 38 & $+0.619$ (0.184) & $-0.421$ (0.878) & $-2.141$ to $+1.300$ \\
Rat 2 (2) & 224 & 201 & $+0.575$ (0.042) & $+0.523$ (0.156) & $+0.216$ to $+0.829$ \\
Rat 3 (2) & 494 & 650 & $+0.436$ (0.029) & $+0.198$ (0.072) & $+0.058$ to $+0.339$ \\
Rat 4 (2) & 84 & 43 & $+0.336$ (0.059) & $+0.248$ (0.265) & $-0.271$ to $+0.767$ \\
Rat 5 (2) & 290 & 268 & $+0.417$ (0.040) & $+0.487$ (0.143) & $+0.207$ to $+0.768$ \\
Five rats (9) & 1,142 & 1,200 & $+0.452$ (0.020) & $+0.296$ (0.058) & $+0.183$ to $+0.409$ \\
\bottomrule\end{tabular}
\end{table}

\begin{table}[htbp]\centering\small
\caption{\textbf{The class contrast across animals.} Inverse-variance combination of the per-animal estimates of Table~\ref{tab:hippocampus} (which differs slightly from the pooled conditional likelihood), the random-effects mean with its modified Hartung--Knapp--Sidik--Jonkman 95\% interval, the between-animal standard deviation (SD; restricted maximum likelihood) and the 95\% prediction interval for a new animal, in log units.}
\label{tab:animals}
\setlength{\tabcolsep}{4pt}
\begin{tabular}{@{}llcccc@{}}\toprule
Animals & Term & Inverse variance & Random effects & SD & New animal \\\midrule
Independent cohort & Three-way & 0.29 (0.18, 0.40) & 0.34 (0.07, 0.61) & 0.13 & $-0.18$ to 0.86 \\
 & Pair & 0.45 (0.41, 0.49) & 0.45 (0.33, 0.58) & 0.08 & 0.16 to 0.75 \\
Seven testable & Three-way & 0.19 (0.13, 0.25) & 0.24 (0.06, 0.42) & 0.14 & $-0.17$ to 0.65 \\
 & Pair & 0.32 (0.29, 0.35) & 0.35 (0.16, 0.55) & 0.20 & $-0.20$ to 0.90 \\
Eight, with Gatsby & Three-way & 0.17 (0.12, 0.23) & 0.20 (0.02, 0.38) & 0.16 & $-0.24$ to 0.64 \\
 & Pair & 0.30 (0.27, 0.33) & 0.32 (0.14, 0.50) & 0.20 & $-0.21$ to 0.84 \\
\bottomrule\end{tabular}
\end{table}

\begin{table}[htbp]\centering\small
\caption{\textbf{Calibration of the independent cohort's marginal class contrast.} Each row gives 200 simulated cohorts at the observed exposure. Mean contrast, empirical standard deviation (SD) and mean unadjusted standard error (SE) are in log odds units. Raw and adjusted give counts of intervals excluding zero before and after multiplying the SE by 1.11. Parentheses give the Wilson interval for the adjusted crossing rate. Rule counts cohorts meeting the full adjusted replication criterion. The planted shift is a positive control. Other conditions keep the direct trio coupling fixed and alter the simulated population as indicated.}\label{tab:marginchecks}
\begin{tabular}{@{}llrrrrrr@{}}\toprule
Series & Changing quantity & Mean & SD & SE & Raw & Adjusted (95\% CI) & Rule \\\midrule
Initial & Rates & $-0.003$ & 0.061 & 0.055 & 15 & 6 (1.4--6.4\%) & 2 \\
Initial & Pair couplings & $+0.028$ & 0.059 & 0.056 & 20 & 13 (3.8--10.8\%) & 6 \\
Initial & Shared gain & $+0.008$ & 0.060 & 0.056 & 12 & 11 (3.1--9.6\%) & 4 \\
Initial & Planted trio shift & $+0.200$ & 0.059 & 0.058 & 187 & 182 (86.2--94.2\%) & 142 \\
Fresh & Rates & $+0.004$ & 0.050 & 0.054 & 7 & 6 (1.4--6.4\%) & 1 \\
Fresh & Pair couplings & $+0.034$ & 0.060 & 0.056 & 23 & 17 (5.4--13.2\%) & 8 \\
Fresh & Shared gain & $+0.005$ & 0.058 & 0.055 & 13 & 3 (0.5--4.3\%) & 2 \\
Fresh & Planted trio shift & $+0.206$ & 0.062 & 0.058 & 188 & 181 (85.6--93.8\%) & 138 \\
\bottomrule\end{tabular}
\end{table}

\paragraph{Pair and state controls.}
The observed pair shift exceeded the range of the original simulations. In a subsequent fit, session-specific pairwise models included changing rates, class-specific pair changes and a common activity state. A session's model was accepted only if its simulations reproduced every cell's participation within 0.02, the spread of the number of active cells within 0.1 in both rests and both class pair changes within 0.05. Prior standard deviations of 0.3, 0.2 and 0.1 for the pair couplings were tried in that order, and the first accepted model was kept. Seven session-specific models met all three criteria. In those sessions the three-way contrast was 0.33 in the recordings and 0.01 on average in the matched simulations. These simulations do not cover the other two sessions. Lowering the minimum field correlation to 0.4 retained a positive estimate, but the pre-rest control also became positive. The primary threshold was specified before inspecting outcomes.

The independent cohort has no expert sleep scoring. We validated a local delta-power proxy on scored recordings in the first cohort and fixed its threshold before applying it in the second. The proxy is the log power at 1--4~Hz of the ripple channel in 4-s windows stepped by 1~s, smoothed by a running median of nine windows and standardized over both rests. A ripple counts as sleep-like when the proxy exceeds 0.60, the threshold that best matched the laboratory's scoring in the development animal (balanced accuracy 0.71, 0.82 and 0.83 in the other three first-cohort animals). The matched comparisons contrasted the rests within thirds of the delta level and, separately, within thirds of the time since the last movement. The class contrast remained positive within delta-power strata and, in an analysis added after the main results, among ripples matched by time since movement (Fig 5B). In Achilles the three-way contrast was 0.20 among ripples scored as non-REM sleep and 0.15 among drowsy or waking ripples. This addresses the measured covariates. Unrecorded aspects of arousal and changes within a scored state remain possible.

The place maps, raster and pattern counts in Fig 4B--D use rat 3's second session. The maps show 24 fields peaking in one running direction, ordered by their peaks. The raster shows 96 cells in ten 10-ms bins around one post-track ripple. Their binary participation gives one of the eight patterns of the illustrated trio. For this trio only the observed allocation of counts across rests is compatible with both sets of pair margins and the combined triple count. It contributes no information about the change by itself. S1 Code supplies the fixed selection rules and the counts.

\paragraph{Steps within the session.}
Fig 5C splits each rest into halves. Achilles's three-way contrast was $-0.04$ (standard error 0.05) within the rest before, 0.25 (0.06) across the maze and $-0.08$ (0.07) within the rest after; its pair contrast was $-0.06$ (0.03), 0.22 (0.04) and $-0.04$ (0.05). In the independent cohort the three-way contrast was 0.14 (0.12), 0.19 (0.10) and 0.07 (0.06), and the pair contrast $-0.02$ (0.03), 0.48 (0.03) and $-0.10$ (0.02). The pair contrast therefore changed mainly across the experience in both cohorts, while the independent cohort's three-way contrast does not locate its change.

\subsection*{D. Replay, population prediction and sensitivity analyses}
\paragraph{A generative model of ripple content.}
A latent state represents one running direction and a track stretch (a 4-cm bin, the bins within 20~cm or within 48~cm of a center bin, about 40~cm and 1~m long, or the entire direction), or no location. Given state $s$ and strength $\omega\in\{1/4,1/2,1,2,4\}$, cell $i$ participates independently with probability $1-\exp[-\omega c_i r_i(s)\,0.1\ \mathrm{s}]$. For a track stretch, $r_i(s)$ is the cell's running rate map averaged over that stretch. For the no-location state it is the mean of the cell's rates across all included spatial bins of its running maps. Each bin has equal weight. The factor $c_i$ scales the rate for cell $i$. We fitted the state and strength weights and the factors separately in each rest by maximum likelihood with accelerated expectation--maximization~\cite{VaradhanRoland2008}. Separate fits allow changes in both the latent distribution and cell-specific factors. A gain from splitting the model cannot by itself identify which aspect changed. In Achilles's right hemisphere on 1 Nov 2013, the fitted weight on stretches up to about 1~m rose from 0.03 before exploration to 0.99 afterward (Fig~6C). The weight on the no-location state fell from 0.46 to 0.01.

Fig 6B shows three post-track ripples from rat 3's second session. Among ripples whose most probable state was a stretch of about 40~cm or 1~m with posterior probability at least 0.8, we chose the three with the most active cells. The posterior is shown for stretches up to about 1~m along the decoded running direction. We compared the measured trio contrast with 200 cohorts simulated from the fitted distributions. A second comparison predicted each trio from the other cells in that ripple. For each ripple, the fitted model of its rest gives the probability $\pi(x)$ of each of the trio's eight patterns $x$, with the posterior over stretch and strength computed without the trio's own cells. Within each rest and class we fitted by maximum likelihood the tilt $p(x)\propto\pi(x)\exp[\beta_1a(x)+\beta_2a(x)\{a(x)-1\}/2+\beta_3\mathbf{1}\{a(x)=3\}]$, where $a(x)$ is the number of active cells. If the cells fire independently given the replayed stretch and strength, $\beta_3$ is zero whatever is replayed; the replay-relative contrast is the after-minus-before change of $\beta_3$, overlapping minus separate. The tilts used every overlapping trio and at most 600 separate pairs and 600 separate trios per recording, with ripples as independent units. Cohorts simulated from the fitted models gave a three-way contrast of 0.28 log units in the independent cohort (central 95\% of 200 cohorts, 0.17 to 0.39), against 0.30 recorded, and 0.11 (0.03 to 0.18) in Achilles, against 0.20. In Achilles the residual shift was 0.12 log units (standard error 0.04), beyond all 200 simulated cohorts, including when coinciding bilateral ripples were treated as one event. In the independent cohort it was $-0.08$ (standard error 0.04), within the central 95\% of the simulated cohorts ($-0.10$ to 0.05). The model described Achilles's ripple patterns more poorly than those in the independent cohort. Fig 6 shows Achilles and the independent cohort; the same comparisons for Cicero and the development animal are in S1 Code (\path{figures/evidence/hippocampus/content_first.tsv}). Cicero's recorded three-way contrast of 0.04 lay within the central 95\% of its simulated cohorts ($-0.12$ to 0.15). In populations simulated with the independent cohort's cells and ripples (32 cohorts per scenario; Fig 6E), the unadjusted estimate rose by 0.45 when replay became stronger and by 0.12 when rare replay tripled, and fell by 0.07 when replay doubled, while the replay-relative estimate stayed within 0.05 of zero in every scenario without a planted change. With a three-way change of 0.4 log units planted in the overlapping trios while replay doubled, the unadjusted estimate averaged 0.37 log units. The replay-relative estimate averaged 0.22, about 59\% of the unadjusted mean. Replay models refitted to the planted populations reproduced a mean change of 0.04. The raw, simulated and adjusted contrasts are different estimands and should not be interpreted as an additive causal decomposition.

\paragraph{Cell factors shared by both rests.}
Because the model refits each cell's rate factor in each rest, part of the reproduced rise could reflect a change of excitability rather than of what was replayed. We refitted the model with one factor per cell for both rests and separate weights of the states and strengths in each rest, by the same accelerated expectation--maximization, and repeated the simulations, 200 cohorts for each cohort with the model refitted to every one. The design, expectations and decision rule were written before the fits. Separate factors fitted better by the Akaike criterion in all nine independent-cohort sessions and all 13 first-cohort hemispheres (by the Bayesian criterion in five and 12), and the separate factors moved between rests by a median of 0.42 and 0.28 on the log scale, indicating rest-dependent differences in the fitted cell-specific rate factors. With shared factors the fitted share of ripples on a stretch still rose after the tracks in all nine sessions. The simulated three-way contrast was 0.25 in the independent cohort (central 95\% of 200 cohorts, 0.15 to 0.33), against 0.30 recorded and 0.28 with separate factors, and the recorded replay-relative contrast stayed within the central 95\% of its cohorts ($-0.10$ to 0.05). In Achilles the shared-factor cohorts gave 0.10 (0.02 to 0.17), about half of the recorded 0.20 as before, and the replay-relative remainder (0.12) again lay beyond every cohort. By the rule written beforehand, the statement that the replay model reproduces the rise in the independent cohort stands with factors fixed across rests. The comparison removes a change of gain common to all states of a cell; it does not remove changes of a field between running and rest, or of excitability that depend on the replayed place.

\paragraph{Prediction of a whole population pattern.}
We scored the binary participation pattern of an entire ripple by multiplying conditional Bernoulli probabilities in a fixed order of place-field peaks. At each step, the participation of preceding cells updated the replay prediction for the next cell. The order indexes cells within one event. Added predictors comprised a cell intercept, pair coefficients for active earlier cells, and class-specific pair changes. A persistent third-cell modulation introduced one coefficient for the number of pairs of active earlier cells that would complete an overlapping trio and one for the corresponding separate-trio count. The two classes have separate baselines in both models, so that a persistent difference between classes is already represented in the reference model. Successive fits add a shared pre-to-post change and an additional change for the overlapping class. Sharing is defined per standard deviation of each count. This conditional predictive coefficient differs from the fixed-margin marginal odds contrast of Section C.

We ran the whole-ripple analyses on all 22 available recording units: the 13 hemispheres of Achilles, Cicero and Gatsby and the nine independent-cohort sessions. The prespecified comparisons and Fig 7 focus on the independent cohort and Achilles, the animal in which the initial three-cell change was observed. S1 Data includes the scores from the other first-cohort animals. We assigned consecutive blocks within each rest to five folds. The pair coefficients carried a Gaussian penalty whose standard deviation was chosen from 0.1, 0.2, 0.4 and 0.8 by fitting the pair model to three of the four training folds and scoring the fourth; replay fitting and this choice used only outer training observations. We scored each held-out ripple once and computed uncertainty from blocks, allowing ripples within a block to be correlated. We estimated each class count's standard deviation from the training blocks and used it unchanged on the held-out blocks. In the independent cohort, adding a persistent modulation gained 39.8 nats across 17,436 held-out ripples (blocked standard error 11.8; positive in eight of nine sessions). An additional class-specific change gained $-2.8$ nats (standard error 5.2). In Achilles the persistent modulation gained 2.7 nats (standard error 3.0) and the class-specific change $-2.2$ (2.3).

\paragraph{Population synchrony.}
Counts of active earlier pairs grow roughly with the square of the number of active earlier cells, so a persistent three-cell term could stand in for ripple-wide synchrony that the replay model and pair edges miss. Before fitting the class-specific terms, we added a class-independent covariate, the number of all active earlier pairs, $k(k-1)/2$ for $k$ active earlier cells, in training-fold units; a sensitivity analysis used $k$, $k^2$ and $k^3$ instead. Blocks, folds, replay fits and penalty selection were those of the whole-ripple analysis, whose held-out scores were reproduced exactly. In the independent cohort synchrony added 10.7 nats over the 17,436 held-out ripples (blocked standard error 4.7), and the class terms still added 33.5 nats beyond it (standard error 10.5; positive in six of nine sessions), 84\% of their gain without the control; with $k$, $k^2$ and $k^3$ they added 33.6 nats (10.3). The class terms needed separate coefficients for the two classes, which gained 25.2 nats over one coefficient shared by both (standard error 8.3). The predictive gain arose principally from separate-field trios. Pooled across sessions with block-based sandwich standard errors, the coefficient of the separate-trio count was $-0.057$ per standard deviation (standard error 0.006; negative in all nine sessions) and that of the overlapping-trio count $-0.002$ (0.004). A cell had a lower fitted probability of firing when it completed a separate-field trio with two active cells, after adjustment for the replay prediction, pair predictors and synchrony. With synchrony in every model, neither a shared change nor a class-specific change improved prediction (3.6 nats, standard error 6.9; $-2.7$, 5.1). In Achilles the estimated gain from the persistent terms beyond synchrony was 1.0 nat (standard error 3.3). In eight simulated cohorts per scenario with the independent cohort's sessions, synchrony alone produced apparent persistent class modulation in every cohort when omitted from the model and in none when included; a planted persistent overlapping-class term was found beyond synchrony in every cohort, and replay alone produced neither.

\paragraph{How the size of a class change is measured.}
We repeated the calibration on 24 simulated cohorts per scenario, matched to each recording design, with these training-fold scales. A crossing required the held-out gain over the shared-change model divided by its blocked standard error to reach 1.96. In simulations matched to the independent cohort, 20 of 24 cohorts crossed this threshold for a planted shift of 0.15 log units per recording standard deviation of the overlapping-class count. No cohort crossed under replay alone or a change shared in the generating units (24 each). The corresponding positive-control estimate of sensitivity was 83\% (exact 95\% binomial interval 63--95\%). With 24 draws, zero crossings in a given null scenario still allows a rate of about 14\% at the upper end of a two-sided 95\% interval.

In simulations matched to Achilles, the apparent difference between classes depended on the units used for the shared change. A class-specific change crossed the threshold in 14 of 24 cohorts in which both classes were changed by the same amount per original recording standard deviation. It crossed in none under replay alone. A shift of $c$ per original count standard deviation $s_k$ in class $k$ corresponds to $c\hat{s}_k/s_k$ per training-fold standard deviation $\hat{s}_k$. If these ratios differ between classes, a shift shared in the generating units is differential in the fitted units. This discrepancy limits interpretation of the standardized class comparison in Achilles. S1 Data reports both scoring rules and every calibration replicate.

We therefore tested a second, directly interpretable unit. An additional active pair of earlier cells now contributes the same count in either class. Dividing both counts by the larger of their two training-fold standard deviations preserves this equality. In the shared-change simulation we gave the two classes the same change per additional pair while retaining their distinct baselines. The replay-only and overlapping-class simulations used exactly the same ripples as before. Before fitting this sensitivity analysis, we required at most one crossing in 24 cohorts under each null and at least 12 under the overlapping-class change, separately in each matched design.

Both matched designs met these criteria (Table~\ref{tab:countsensitivity}). On the recordings, allowing the classes to change differently gained $-6.5$ nats (blocked standard error 3.9) in the independent cohort and $-0.05$ (3.3) in Achilles. Thus the common-unit comparison supplied no predictive evidence of different changes per active pair. It answers a different question from equality per class standard deviation. The simulations cover these recording sizes, the specified replay law and one planted effect size.

\begin{table}[!htbp]
\centering\small
\setlength{\tabcolsep}{4pt}
\caption{\textbf{Detection of a class-specific change in matched population simulations.} Entries give the numbers of cohorts, out of 24 per condition, in which the held-out gain of a class-specific change over the shared-change model reached 1.96 blocked standard errors. Per class SD, the primary unit, divides each class's count of active pairs by its training-fold standard deviation; per active pair, the unit of the sensitivity analysis, gives both counts the same unit. Replay alone has no residual change. In the shared-change column, the two classes have different baselines. Their changes are equal per original-recording class SD in the first row for each cohort and per additional active pair in the second. Only the overlapping class changes in the last column.}
\label{tab:countsensitivity}
\begin{tabular}{@{}llrrr@{}}
\toprule
Matched to & Count unit & Replay alone & Shared change & Overlap change \\
\midrule
Independent cohort & Per class SD & 0 & 0 & 20 \\
Independent cohort & Per active pair & 0 & 0 & 24 \\
Achilles & Per class SD & 0 & 14 & 24 \\
Achilles & Per active pair & 0 & 0 & 24 \\
\bottomrule
\end{tabular}
\end{table}

\paragraph{Timing and alternative replay decoders.}
For timing we ordered ripples from both rests consecutively, omitting the experience itself. A change point is therefore a fraction of ordered events, not elapsed time. The replay search compared candidate splits from 0.05 to 0.95 in increments of 0.05 with at least 30 ripples per side. It fit both a model split at a candidate boundary and a single distribution. We formed the cross-validation blocks within each known rest. In the boundary-search arm, the training criterion selected among prespecified ripple ranks and received no event label for the split. For comparison, another arm fixed the split at the true boundary between the rests. The residual modulation's location was selected for the shared-change model, then the differential change was scored at that location. The two contrasts must be interpreted separately. In the independent cohort the learned split, selected without the event labels, improved held-out prediction over a single replay model in seven of nine sessions, but its pooled standardized gain of 1.84 fell below the prespecified 1.96. In Achilles the full-sample replay split lay near the maze in two of four hemispheres, below the expected three. The temporal resolution of the replay shift is therefore limited in these recordings. In the independent cohort, permitting residual modulation to change at its selected boundary scored 41 nats below persistence (blocked standard error 14). Adding the differential class change at that boundary gained 6.8 nats (standard error 10.4).

As a retrospective design comparison, the schedule, a fixed split at one third, represents roughly one hour of pre-track rest and two hours of post-track rest, under equal ripple rates. Both the schedule and the fitted full-sample split lay within one tenth of the true boundary in six of nine sessions. The median absolute error was 0.068 of the ripple sequence for the schedule and 0.040 for the fitted split. Relative to the schedule, the learned split gained 277 nats across 17,436 held-out ripples (block standard error 801, six of nine sessions positive). Supplying the true boundary gained 1,485 nats (standard error 499, eight of nine). The schedule itself gained 1,010 nats over no split, a stationary law (standard error 506). This post hoc comparison supports a difference between the two experimental rests and leaves the onset poorly determined from ripple activity alone.

We also evaluated a constant-speed sequence model and a state-space decoder with stationary, continuous and fragmented dynamics, motivated by work on hippocampal replay~\cite{Denovellis2021}. The task was to predict whether a held-out cell fired during a ripple from the other cells. Both predicted held-out cells worse than the replay model of Fig 6: the sequence model in both cohorts and the state-space fit in 21 of 22 recordings. These scores address cell participation under the fitted implementations, rather than accuracy in decoding a known replay trajectory.
\subsection*{E. Reproducing the figures}
S1 Code is the study export of release \texttt{vine-modulation-study-v7} of the DVC repository (\url{https://github.com/KempnerInstitute/DVC}), whose tag points to the commit
\begin{verbatim}
02f513d9371e11e2361e975179befbfd195b5d95
\end{verbatim}
S1 Code includes the seven scripts that generate Figs 1--7 (\path{draw_fig1_concept.py} through \path{draw_fig7_whole.py}) and \path{make_hippocampus_table.py}, which generates Table~\ref{tab:hippocampus}. The source table for Fig~1D gives the pairwise laws for $(X,Z)$ and $(Y,Z)$. The archive uses the estimators, experiments and numerical inputs from the tagged release. Its manifest gives a SHA-256 checksum for each file and identifies the corresponding tagged sources for the eight scripts and the Fig~1 source table. The code is distributed under the MIT License. The module \texttt{dvc\_package.modulation} implements \dvcmod{}, including a batched implementation of the \mbox{DVC-switch} edge objective in \path{src/dvc_package/modulation/paths.py}. The companion study uses a separate module, \texttt{dvc\_package.time}. Its \mbox{DVC-smooth} and \mbox{DVC-switch} estimators and family-switch benchmark are available in release \href{https://github.com/KempnerInstitute/DVC/tree/edge-dynamics-study-v1/projects/edge_dynamics}{\texttt{edge-dynamics-study-v1}} of the same repository (\path{projects/edge_dynamics}). The study ran under Python 3.10.13 with NumPy 2.2.6, SciPy 1.15.3, Matplotlib 3.10.6, openpyxl 3.1.5, h5py 3.13.0 and pytest 9.0.2 (\path{projects/vine_modulation/requirements.txt}). The optional additive-copula comparator of Fig 3 uses R with gamCopula 0.0-8, VineCopula 2.6.1, mgcv and jsonlite.

Follow the environment setup in the README at the root of S1 Code. From that root, enter the study directory and run the example for the measurements at hand. Both examples generate their own data and save their results as JSON files. The study directory also contains the population search, the hippocampal analyses and the figure scripts.
\begin{verbatim}
cd projects/vine_modulation
python run_examples.py continuous continuous.json
python run_examples.py spikes spikes.json
\end{verbatim}
For continuous measurements, start with \texttt{continuous}. On a specified vine edge it returns the true and fitted baseline and modulation paths and the test log density. To search for participants, the public \texttt{fit} function accepts one observations-by-variables array per window in each of four splits for fitting, validation, confirmation and scoring. Its output identifies the selected edges and features, their change tests and their held-out density scores. With serial dependence, use separated blocks for the splits.

For binary observations, start with \texttt{spikes}. It lists all eight patterns before and after a simulated change, shows their identical pair counts, and estimates the shift in three-way log odds. For recorded data, \texttt{pooled\_change} takes two event-by-cell matrices and the indices of the trios to pool. It returns a common shift and its standard error.

For prediction of complete ripple patterns, \path{experiments/e69_replay_vine.py} uses the ordered binary population, place-field classes and the replay prediction for each cell. Its output compares held-out log scores for the nested population models. The README gives the cohort preparation and scoring commands. The figure scripts use the supplied numerical inputs, and S1 Data documents the units and denominators for the main panels.

Table~\ref{tab:figuremap} maps each figure to its script, its numerical inputs and the drivers that produced them. From the study directory, the commands
\begin{verbatim}
python figures/SCRIPT OUTPUT.pdf OUTPUT.csv
python figures/figure_source_data.py OUTPUT.xlsx
\end{verbatim}
draw a figure from the included inputs, writing its plotted values to the CSV file, and rebuild S1 Data. Redrawing needs no recording. Rerunning a driver from the recordings needs the DANDI and Dryad datasets and the session commands of the README.

\begin{table}[htbp]\centering\footnotesize
\setlength{\tabcolsep}{3pt}
\caption{\textbf{From the study code to each figure.} Paths are relative to \texttt{projects/vine\_modulation/} in S1 Code. Scripts are in \texttt{figures/} and inputs in \texttt{figures/evidence/}; each script draws its figure from these inputs alone.}\label{tab:figuremap}
\begin{tabular}{@{}l>{\raggedright\arraybackslash}p{0.2\linewidth}>{\raggedright\arraybackslash}p{0.34\linewidth}>{\raggedright\arraybackslash}p{0.36\linewidth}@{}}
\toprule
Fig & Script & Numerical inputs & Drivers that produced the inputs \\
\midrule
1 & \path{draw_fig1_concept.py} & \path{worked.json}, \path{fitted_path_examples.json} & \path{worked_examples.py}; the family path is a saved \mbox{DVC-switch} fit from the companion study (Section B) \\\addlinespace[2pt]
2 & \path{draw_fig2_worked.py} & \path{worked.json} & \path{worked_examples.py}; \path{run_examples.py} for the binary example \\\addlinespace[2pt]
3 & \path{draw_fig3_recovery.py} & \path{figures/known_edge_examples_with_moments.tsv}, \path{known_edge_timing_with_moments.csv}, \path{worked.json}, \path{challenge_terms.tsv}, \path{e80_episodes.tsv} & \path{experiments/e17_joint_trajectories.py}, \path{experiments/e17b_addendum.py}, \path{state_shift/fig3_moment.py} and \path{figures/known_edge_timing.py}; \path{experiments/e31_challenge.py}; \path{experiments/e80_quartets.py} \\\addlinespace[2pt]
4 & \path{draw_fig4_hippocampus.py} & \path{figures/hippocampus_examples.json}, \path{hippocampus/first_cohort_*.tsv}, \path{hippocampus/second_cohort.tsv} & \path{real_data/hippocampal_census.py}, \path{real_data/hippocampal_place_fields.py} and \path{real_data/hippocampal_study.py}; \path{real_data/dryad_cohort.py} \\\addlinespace[2pt]
5 & \path{draw_fig5_checks.py} & \path{figures/e65_intervals.tsv}, \path{figures/e65_summary.json}, \path{figures/e64_posthoc_states.tsv}, \path{hippocampus/steps.tsv} & \path{experiments/e65_pairwise_fit.py}; the state and stillness strata, with the delta-power rule of \path{real_data/sleep_states.py} \\\addlinespace[2pt]
6 & \path{draw_fig6_replay.py} & \path{figures/hippocampus_examples.json}, \path{figures/e66_check.tsv}, \path{hippocampus/content_*.tsv}, \path{hippocampus/content_laws_*.tsv}, \path{hippocampus/shared_factor_content.tsv} & \path{real_data/hippocampal_posthoc_content.py} and \path{real_data/dryad_posthoc_content.py}; \path{real_data/shared_factor_content.py}; \path{experiments/e66_content_law_check.py} \\\addlinespace[2pt]
7 & \path{draw_fig7_whole.py} & \path{hippocampus/synchrony_recordings.tsv}, \path{hippocampus/synchrony_summary.json}, \path{hippocampus/fold_calibration.tsv}, \path{hippocampus/common_count_scenarios.tsv}, \path{hippocampus/schedule_predictions.tsv}, \path{figures/timing_profiles.tsv} & \path{experiments/e69_replay_vine.py}, \path{experiments/e79_synchrony.py} and \path{experiments/e71_blind_timing.py}; the fold and schedule audits \path{experiments/fold_scale_audit.py}, \path{experiments/replay_schedule_control.py}, \path{experiments/summarize_fold_calibration.py} and \path{experiments/summarize_common_count.py} \\
\bottomrule
\end{tabular}
\end{table}

\paragraph{When the analyses and their decision rules were fixed.}
Table~\ref{tab:status} records when each analysis was designed relative to the results that could have influenced it, and whether its protocol or decision rule was recorded before it was run. Breakdowns by hemisphere or session are descriptive, as is the count of positive mean density gains among weak reversals in the blind search.

\begin{table}[htbp]\centering\footnotesize
\setlength{\tabcolsep}{3pt}
\caption{\textbf{When each analysis and its decision rule were fixed.} Prespecified refers to criteria recorded before the analysis in that row. Secondary analyses may have been motivated by results of an earlier comparison.}\label{tab:status}
\begin{tabularx}{\linewidth}{@{}>{\raggedright\arraybackslash}p{0.38\linewidth}l>{\raggedright\arraybackslash}X@{}}
\toprule
Analysis & Section & When designed, and its rule \\
\midrule
Timing on a known edge; 50-variable search & B & Estimator and design fixed before the datasets were generated \\\addlinespace[2pt]
Segmented-moment timing comparison & B & Secondary analysis of the original datasets after the vine results were known. The comparison was specified before fitting the moment model. \\\addlinespace[2pt]
Reversal invisible to the ordinary third moment, with the trio specified & B & Designed after the original benchmarks and specified before simulation. \\\addlinespace[2pt]
Joint-event forecasts by both methods & B & Designed after the reversal analysis and specified before forecasting. \\\addlinespace[2pt]
Bounded percentile features & B & Motivated by the first reversal comparison and prespecified for independent simulated datasets. \\\addlinespace[2pt]
Transfer to the timing and population benchmarks; blind nominations under common confirmation & B & Prespecified secondary comparisons. S1 Data distinguishes the original and independent blind-search datasets. \\\addlinespace[2pt]
Fourth-order episodes without constant triples & B & Designed after the primary population analysis. Expected outcomes and the decision criterion were specified before simulation. \\\addlinespace[2pt]
Class contrasts and their decision rules & C & Specified before estimating the contrast in each cohort, beginning with the first cohort. \\\addlinespace[2pt]
Large-exposure calibration of the marginal contrast & C & After both the finite-sample and the recording contrasts were known \\\addlinespace[2pt]
Contrast across animals & C & Descriptive analysis designed after the primary cohort results, with no prespecified decision criterion. \\\addlinespace[2pt]
Delta-power rule for sleep-like state; replay model and its trio comparisons; whole-ripple comparisons; alternative replay decoders; timing criteria; criteria of the common-unit sensitivity analysis & C, D & Motivated by the class contrasts. Criteria were specified before each secondary analysis. \\\addlinespace[2pt]
Pairwise-model check; match on time since movement; schedule reference & C, D & Defined after the corresponding results were known \\\addlinespace[2pt]
Population synchrony; replay with cell factors shared by both rests & D & Designed after the primary population analyses. Expected outcomes and criteria were specified before fitting. \\
\bottomrule
\end{tabularx}
\end{table}
\fi
\ifdefined\JournalEdition
  \begingroup\small
  \let\articlebibitem\bibitem
  \renewcommand{\bibitem}{\setlength{\itemsep}{1pt}\setlength{\parsep}{0pt}\articlebibitem}
\fi
\ifdefined\SupportEdition\def\printreferences{1}\fi
\ifdefined\JournalEdition\def\printreferences{1}\fi
\ifdefined\printreferences
\bibliographystyle{plos2025}
\bibliography{refs}

@article{Pereira2022,
  author  = {Pereira, Talmo D. and Tabris, Nathaniel and Matsliah, Arie and Turner, David M. and Li, Junyu and Ravindranath, Shruthi and Papadoyannis, Eleni S. and Normand, Edna and Deutsch, David S. and Wang, Z. Yan and McKenzie-Smith, Grace C. and Mitelut, Catalin C. and Castro, Marielisa Diez and D'Uva, John and Kislin, Mikhail and Sanes, Dan H. and Kocher, Sarah D. and Wang, Samuel S.-H. and Falkner, Annegret L. and Shaevitz, Joshua W. and Murthy, Mala},
  title   = {{SLEAP}: A deep learning system for multi-animal pose tracking},
  journal = {Nature Methods},
  year    = {2022},
  volume  = {19},
  number  = {4},
  pages   = {486--495},
  doi     = {10.1038/s41592-022-01426-1}
}

@article{Stringer2019,
  author  = {Stringer, Carsen and Pachitariu, Marius and Steinmetz, Nicholas and Reddy, Charu Bai and Carandini, Matteo and Harris, Kenneth D.},
  title   = {Spontaneous behaviors drive multidimensional, brainwide activity},
  journal = {Science},
  year    = {2019},
  volume  = {364},
  number  = {6437},
  pages   = {eaav7893},
  doi     = {10.1126/science.aav7893}
}

@article{Bedford2002,
  author  = {Bedford, T. and Cooke, R. M.},
  title   = {Vines---a new graphical model for dependent random variables},
  journal = {The Annals of Statistics},
  volume  = {30},
  number  = {4},
  pages   = {1031--1068},
  year    = {2002},
  doi     = {10.1214/aos/1031689016}
}

@article{Aas2009,
  author  = {Aas, K. and Czado, C. and Frigessi, A. and Bakken, H.},
  title   = {Pair-copula constructions of multiple dependence},
  journal = {Insurance: Mathematics and Economics},
  volume  = {44},
  number  = {2},
  pages   = {182--198},
  year    = {2009},
  doi     = {10.1016/j.insmatheco.2007.02.001}
}

@article{AlmeidaCzadoManner2016,
  author  = {Almeida, C. and Czado, C. and Manner, H.},
  title   = {Modeling high-dimensional time-varying dependence using dynamic {D}-vine models},
  journal = {Applied Stochastic Models in Business and Industry},
  volume  = {32},
  number  = {5},
  pages   = {621--638},
  year    = {2016},
  doi     = {10.1002/asmb.2182}
}

@unpublished{KreuzerCzado2019,
  author  = {Kreuzer, A. and Czado, C.},
  title   = {Bayesian inference for dynamic vine copulas in higher dimensions},
  note    = {{arXiv}:1911.00702 [preprint]},
  year    = {2019},
  doi     = {10.48550/arXiv.1911.00702},
  url     = {https://arxiv.org/abs/1911.00702}
}

@unpublished{SafaaiMarinVargas2026DVC,
  author = {Safaai, Houman and Marin Vargas, Alessandro},
  title = {Dynamic Vine Copulas: Detecting and Quantifying Time-Varying Multivariate Dependence},
  year = {2026},
  note = {Manuscript. \href{https://arxiv.org/abs/2605.03061}{Related preprint}. \href{https://github.com/KempnerInstitute/DVC/tree/edge-dynamics-study-v1/projects/edge_dynamics}{Study software and benchmark}}
}

@article{AcarGenestNeslehova2012,
  author  = {Acar, E. F. and Genest, C. and Ne{\v{s}}lehov{\'a}, J.},
  title   = {Beyond simplified pair-copula constructions},
  journal = {Journal of Multivariate Analysis},
  volume  = {110},
  pages   = {74--90},
  year    = {2012},
  doi     = {10.1016/j.jmva.2012.02.001}
}

@article{VatterNagler2018,
  author = {Vatter, Thibault and Nagler, Thomas},
  title = {Generalized Additive Models for Pair-Copula Constructions},
  journal = {Journal of Computational and Graphical Statistics},
  volume = {27},
  number = {4},
  pages = {715--727},
  year = {2018},
  doi = {10.1080/10618600.2018.1451338},
  url = {https://arxiv.org/abs/1608.01593}
}

@article{Kudryashova2022,
  author  = {Kudryashova, Nina and Amvrosiadis, Theoklitos and Dupuy, Nathalie and Rochefort, Nathalie and Onken, Arno},
  title   = {Parametric {Copula-GP} model for analyzing multidimensional neuronal and behavioral relationships},
  journal = {PLOS Computational Biology},
  year    = {2022},
  volume  = {18},
  number  = {1},
  pages   = {e1009799},
  doi     = {10.1371/journal.pcbi.1009799}
}

@article{KurzSpanhel2022,
  author  = {Kurz, Malte S. and Spanhel, Fabian},
  title   = {Testing the simplifying assumption in high-dimensional vine copulas},
  journal = {Electronic Journal of Statistics},
  volume  = {16},
  number  = {2},
  pages   = {5226--5276},
  year    = {2022},
  doi     = {10.1214/22-EJS2051}
}

@article{WilsonMcNaughton1994,
  author  = {Wilson, Matthew A. and McNaughton, Bruce L.},
  title   = {Reactivation of hippocampal ensemble memories during sleep},
  journal = {Science},
  year    = {1994},
  volume  = {265},
  number  = {5172},
  pages   = {676--679},
  doi     = {10.1126/science.8036517}
}

@article{ONeill2008,
  author  = {O'Neill, Joseph and Senior, Timothy J. and Allen, Kevin and Huxter, John R. and Csicsvari, Jozsef},
  title   = {Reactivation of experience-dependent cell assembly patterns in the hippocampus},
  journal = {Nature Neuroscience},
  year    = {2008},
  volume  = {11},
  number  = {2},
  pages   = {209--215},
  doi     = {10.1038/nn2037}
}

@article{LeeWilson2002,
  author  = {Lee, Albert K. and Wilson, Matthew A.},
  title   = {Memory of sequential experience in the hippocampus during slow wave sleep},
  journal = {Neuron},
  year    = {2002},
  volume  = {36},
  number  = {6},
  pages   = {1183--1194},
  doi     = {10.1016/S0896-6273(02)01096-6}
}

@article{Macke2011,
  author = {Macke, Jakob H. and Opper, Manfred and Bethge, Matthias},
  title = {Common input explains higher-order correlations and entropy in a simple model of neural population activity},
  journal = {Physical Review Letters},
  year = {2011}, volume = {106}, number = {20}, pages = {208102},
  doi = {10.1103/PhysRevLett.106.208102}
}

@article{Tirole2022,
  author  = {Tirole, Margot and Huelin Gorriz, Marta and Takigawa, Masahiro and Kukovska, Lilia and Bendor, Daniel},
  title   = {Experience-driven rate modulation is reinstated during hippocampal replay},
  journal = {eLife},
  year    = {2022},
  volume  = {11},
  pages   = {e79031},
  doi     = {10.7554/eLife.79031}
}

@article{Schneidman2006,
  author  = {Schneidman, E. and Berry II, M. J. and Segev, R. and Bialek, W.},
  title   = {Weak pairwise correlations imply strongly correlated network states in a neural population},
  journal = {Nature},
  volume  = {440},
  number  = {7087},
  pages   = {1007--1012},
  year    = {2006},
  doi     = {10.1038/nature04701}
}

@article{Ganmor2011,
  author  = {Ganmor, E. and Segev, R. and Schneidman, E.},
  title   = {Sparse low-order interaction network underlies a highly correlated and learnable neural population code},
  journal = {Proceedings of the National Academy of Sciences},
  volume  = {108},
  number  = {23},
  pages   = {9679--9684},
  year    = {2011},
  doi     = {10.1073/pnas.1019641108}
}

@article{CaycoGajic2015,
  author = {Cayco-Gajic, Natasha A. and Zylberberg, Joel and Shea-Brown, Eric},
  title = {Triplet correlations among similarly tuned cells impact population coding},
  journal = {Frontiers in Computational Neuroscience},
  year = {2015}, volume = {9}, pages = {57},
  doi = {10.3389/fncom.2015.00057}
}

@article{Shimazaki2012,
  author  = {Shimazaki, H. and Amari, S.-I. and Brown, E. N. and Gr{\"u}n, S.},
  title   = {State-space analysis of time-varying higher-order spike correlation for multiple neural spike train data},
  journal = {PLoS Computational Biology},
  volume  = {8},
  number  = {3},
  pages   = {e1002385},
  year    = {2012},
  doi     = {10.1371/journal.pcbi.1002385}
}

@article{GrosmarkBuzsaki2016,
  author  = {Grosmark, Andres D. and Buzs{\'a}ki, Gy{\"o}rgy},
  title   = {Diversity in neural firing dynamics supports both rigid and learned hippocampal sequences},
  journal = {Science},
  year    = {2016},
  volume  = {351},
  number  = {6280},
  pages   = {1440--1443},
  doi     = {10.1126/science.aad1935}
}

@article{HaslbeckWaldorp2020,
  author = {Haslbeck, Jonas M. B. and Waldorp, Lourens J.},
  title = {{mgm}: Estimating Time-Varying Mixed Graphical Models in High-Dimensional Data},
  journal = {Journal of Statistical Software},
  year = {2020}, volume = {93}, number = {8}, pages = {1--46},
  doi = {10.18637/jss.v093.i08}
}

@inproceedings{Safaai2026VDC,
  author    = {Safaai, Houman},
  title     = {Amortized Vine Copulas for High-Dimensional Density and Information Estimation},
  booktitle = {The Fortieth Annual Conference on Neural Information Processing Systems},
  year      = {2026},
  url       = {https://openreview.net/forum?id=gVrwhk9HGC}
}

@article{StorathKieferWeinmann2019,
  author  = {Storath, Martin and Kiefer, Lukas and Weinmann, Andreas},
  title   = {Smoothing for signals with discontinuities using higher order {M}umford-{S}hah models},
  journal = {Numerische Mathematik},
  volume  = {143},
  number  = {2},
  pages   = {423--460},
  year    = {2019},
  doi     = {10.1007/s00211-019-01052-8}
}

@article{BenjaminiHochberg1995,
  author  = {Benjamini, Yoav and Hochberg, Yosef},
  title   = {Controlling the false discovery rate: a practical and powerful approach to multiple testing},
  journal = {Journal of the Royal Statistical Society: Series B (Methodological)},
  volume  = {57},
  number  = {1},
  pages   = {289--300},
  year    = {1995},
  doi     = {10.1111/j.2517-6161.1995.tb02031.x}
}

@article{PanagiotelisCzadoJoe2012,
  author = {Panagiotelis, Anastasios and Czado, Claudia and Joe, Harry},
  title = {Pair Copula Constructions for Multivariate Discrete Data},
  journal = {Journal of the American Statistical Association},
  year = {2012}, volume = {107}, number = {499}, pages = {1063--1072},
  doi = {10.1080/01621459.2012.682850}
}

@article{GenestNeslehova2007,
  author = {Genest, Christian and Ne{\v s}lehov{\'a}, Johanna},
  title = {A primer on copulas for count data},
  journal = {ASTIN Bulletin},
  year = {2007}, volume = {37}, number = {2}, pages = {475--515},
  doi = {10.2143/AST.37.2.2024077}
}

@article{Bartlett1935,
  author  = {Bartlett, M. S.},
  title   = {Contingency table interactions},
  journal = {Supplement to the Journal of the Royal Statistical Society},
  year    = {1935},
  volume  = {2},
  number  = {2},
  pages   = {248--252},
  doi     = {10.2307/2983639}
}

@article{Agresti1992,
  author  = {Agresti, Alan},
  title   = {A survey of exact inference for contingency tables},
  journal = {Statistical Science},
  year    = {1992},
  volume  = {7},
  number  = {1},
  pages   = {131--153},
  doi     = {10.1214/ss/1177011454}
}

@article{Zelen1971,
  author  = {Zelen, M.},
  title   = {The analysis of several $2\times 2$ contingency tables},
  journal = {Biometrika},
  year    = {1971},
  volume  = {58},
  number  = {1},
  pages   = {129--137},
  doi     = {10.1093/biomet/58.1.129}
}

@book{GrosmarkData,
  author  = {Grosmark, Andres D. and Buzs{\'a}ki, Gy{\"o}rgy},
  title   = {Diversity in neural firing dynamics supports both rigid and learned hippocampal sequences},
  year    = {2026},
  publisher = {DANDI Archive},
  note = {Dataset 000044, version 0.261106.0236},
  doi     = {10.48324/dandi.000044/0.261106.0236},
  url     = {https://doi.org/10.48324/dandi.000044/0.261106.0236}
}

@book{TiroleData,
  author  = {Takigawa, Masahiro and Kukovska, Lilia and Tirole, Margot and Huelin, Marta and Bendor, Daniel},
  title   = {Experience-driven rate modulation is reinstated during hippocampal replay},
  year    = {2023},
  publisher = {Dryad},
  note = {Dataset, version 13},
  doi     = {10.5061/dryad.ksn02v76h},
  url     = {https://doi.org/10.5061/dryad.ksn02v76h}
}

@article{Rosenblatt1952,
  author  = {Rosenblatt, Murray},
  title   = {Remarks on a multivariate transformation},
  journal = {The Annals of Mathematical Statistics},
  volume  = {23},
  number  = {3},
  pages   = {470--472},
  year    = {1952},
  doi     = {10.1214/aoms/1177729394}
}

@article{Hoeffding1948,
  author  = {Hoeffding, Wassily},
  title   = {A class of statistics with asymptotically normal distribution},
  journal = {The Annals of Mathematical Statistics},
  volume  = {19},
  number  = {3},
  pages   = {293--325},
  year    = {1948},
  doi     = {10.1214/aoms/1177730196}
}

@article{GenestHronNeslehova2023,
  author  = {Genest, C. and Hron, K. and Ne{\v{s}}lehov{\'a}, J. G.},
  title   = {Orthogonal decomposition of multivariate densities in {B}ayes spaces and relation with their copula-based representation},
  journal = {Journal of Multivariate Analysis},
  volume  = {198},
  pages   = {105228},
  year    = {2023},
  doi     = {10.1016/j.jmva.2023.105228}
}

@article{StoeberJoeCzado2013,
  author  = {St{\"o}ber, J. and Joe, H. and Czado, C.},
  title   = {Simplified pair copula constructions---Limitations and extensions},
  journal = {Journal of Multivariate Analysis},
  volume  = {119},
  pages   = {101--118},
  year    = {2013},
  doi     = {10.1016/j.jmva.2013.04.014}
}

@article{RoverKnappFriede2015,
  author = {R{\"o}ver, Christian and Knapp, Guido and Friede, Tim},
  title = {{Hartung-Knapp-Sidik-Jonkman} approach and its modification for random-effects meta-analysis with few studies},
  journal = {BMC Medical Research Methodology},
  year = {2015}, volume = {15}, number = {1}, pages = {99},
  doi = {10.1186/s12874-015-0091-1}
}

@article{HigginsThompsonSpiegelhalter2009,
  author = {Higgins, Julian P. T. and Thompson, Simon G. and Spiegelhalter, David J.},
  title = {A re-evaluation of random-effects meta-analysis},
  journal = {Journal of the Royal Statistical Society Series A: Statistics in Society},
  year = {2009}, volume = {172}, number = {1}, pages = {137--159},
  doi = {10.1111/j.1467-985X.2008.00552.x}
}

@article{VaradhanRoland2008,
  author  = {Varadhan, Ravi and Roland, Christophe},
  title   = {Simple and globally convergent methods for accelerating the convergence of any {EM} algorithm},
  journal = {Scandinavian Journal of Statistics},
  year    = {2008},
  volume  = {35},
  number  = {2},
  pages   = {335--353},
  doi     = {10.1111/j.1467-9469.2007.00585.x}
}

@article{Denovellis2021,
  author  = {Denovellis, Eric L. and Gillespie, Anna K. and Coulter, Michael E. and Sosa, Marielena and Chung, Jason E. and Eden, Uri T. and Frank, Loren M.},
  title   = {Hippocampal replay of experience at real-world speeds},
  journal = {eLife},
  year    = {2021},
  volume  = {10},
  pages   = {e64505},
  doi     = {10.7554/eLife.64505}
}
\fi
\ifdefined\JournalEdition
\endgroup
\section*{Supporting information}
\noindent\textbf{S1 Text.} Estimator definitions, simulation design, recording protocols, calibration and sensitivity analyses.\\*
\textbf{S1 Data.} Numerical source data for Figs 1--7 (XLSX).\\*
\textbf{S1 Code.} Analysis software, examples and instructions for the main figures (ZIP).
\fi
\end{document}